\documentclass[12pt,reqno]{amsproc}

\usepackage[margin=1in]{geometry}

\usepackage[T1]{fontenc}
\usepackage{bbm}
\usepackage[usenames]{color}
\usepackage{mathpazo}
\usepackage{amsmath,amssymb,amsthm}
\usepackage{wrapfig}
\usepackage{tikz-cd}
\usepackage[shortlabels]{enumitem}
\usepackage{cite}
\usepackage{comment}

\usepackage{physics}

\usepackage{caption}
\usepackage{mathrsfs,bm,nicefrac}
\usepackage[all,cmtip]{xy}
\usepackage{subcaption}

\newcommand{\orcid}[1]{\href{https://orcid.org/#1}{\includegraphics[width=10pt]{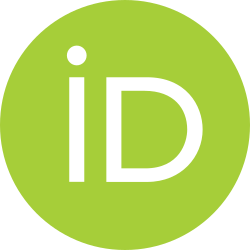}}}

\definecolor{PineGreen}{rgb}{0.0,0.47,0.44}
\definecolor{MidnightBlue}{rgb}{0.1,0.1,0.44}
\definecolor{magenta}{rgb}{1.0,0.0,1.0}
\definecolor{bl1}{HTML}{4479A1}
\definecolor{pur1}{HTML}{52196D}
\definecolor{mag1}{HTML}{2AD0F1}
\definecolor{org1}{rgb}{.92,.39.21}
\definecolor{pur2}{rgb}{.53,.47,.7}
\definecolor{desycyan}{rgb}{0.00,0.68,0.93}
\definecolor{desyorange}{rgb}{0.96,0.52,0.07}
\definecolor{desygray}{rgb}{0.47,0.47,0.47}

\usepackage{hyperref}
\hypersetup{
	colorlinks=true,
	linkcolor=desycyan,
	citecolor=PineGreen,
	filecolor=magenta,
	urlcolor=desyorange
}
\usepackage{cleveref}
\crefname{equation}{Eq.}{Eqs.}
\Crefname{equation}{Equation}{Equations}

\crefname{figure}{Fig.}{Figs.}
\Crefname{figure}{Figure}{Figures}

\crefname{section}{Section}{Sections}

\crefname{appendix}{Appendix}{Appendices}

\usepackage[labeled,resetlabels]{multibib}
\newcites{P}{Publications}

\makeatletter
\newcommand{\eqnum}{\refstepcounter{equation}\textup{\tagform@{\theequation}}}
\makeatother
\newtheoremstyle{bolddefinition}
{5pt}
{7pt}
{}
{}
{\bfseries}
{.}
{.5em}
{}

\newtheoremstyle{boldtheorem}
{7pt}
{7pt}
{\itshape}
{}
{\bfseries}
{.}
{.5em}
{}

\theoremstyle{boldtheorem}
\newtheorem{theorem}{Theorem}
\numberwithin{theorem}{section}

\newtheorem*{theorem*}{Theorem}

\theoremstyle{bolddefinition}

\newtheorem{remark}[theorem]{Remark}

\AtEndEnvironment{example}{\null\hfill\ensuremath{\diamond}}

\AtEndEnvironment{remark}{\null\hfill\ensuremath{\spadesuit}}

\newcommand{\cI}{\mathcal{I}}

\newcommand{\cM}{\mathcal{M}}

\makeatletter
\DeclareRobustCommand
\myvdots{\vbox{\baselineskip4\p@ \lineskiplimit\z@
		\hbox{.}\hbox{.}\hbox{.}}}
\makeatother

\usepackage{tikz}    
\usetikzlibrary{graphs,graphs.standard,calc,automata}

\usepackage[foot]{amsaddr}

\usepackage{tikz-feynman}
\tikzfeynmanset{compat=1.1.0}

\def\DD{D\kern-.7em\raise0.3ex\hbox{\char '55}\kern.33em}

\usepackage{booktabs}
\usepackage{colortbl}
\definecolor{Ftitle}{RGB}{11,46,108}
\colorlet{tableheadcolor}{Ftitle!25} 
\colorlet{tablerowcolor}{gray!10} 
\newcommand{\eps}{\varepsilon}

\title{Renormalizing Only Physical Parameters
}

\author{Felix Forner\orcid{0009-0002-9436-5627}}
\email{\href{mailto:felix.forner@tum.de}{felix.forner@tum.de}}
\address[FF]{Technical University of Munich, TUM School of Natural Sciences,\newline
\hspace*{1.35cm}Physics Department, James-Franck-Stra\textup{\ss}e 1, D-85748 Garching, Germany}

\author{Felix Tellander\orcid{0000-0001-6418-8047}}
\email{\href{mailto:felix@tellander.se}{felix@tellander.se}}
\address[FT]{School of Mathematics and Hamilton Mathematics Institute, Trinity College,\newline
\hspace*{1.35cm}Dublin 2, Ireland}
\date{\today}

\begin{document}
\vspace*{-2\baselineskip}%
\hspace*{\fill} \mbox{\footnotesize{\textsc{TUM-HEP-1625/26}}}

\begin{abstract}
Quantum field theories, even renormalizable ones, contain infinitely many divergent integrals. Conventional renormalization introduces counterterms so that every Green's function is rendered finite order by order in perturbation theory. This is stronger than the physical requirement of observables being finite. We show, for scalar theories with and without mixing, how amplitudes and pole masses can be renormalized consistently to all loop orders even when every Green's function is left divergent.

In the basis of mass eigenstates, Green's functions that cannot be rendered finite by counterterms of the parameters in the Lagrangian together with a conventional symmetric field renormalization appear already in the Standard Model, as well as in its multi-Higgs extensions and in dark photon models of dark matter. Despite this obstruction, we show that the physical observables remain renormalizable to all loop orders by only renormalizing the physical parameters.
\end{abstract}
\maketitle

\setcounter{tocdepth}{2}
\tableofcontents 
\newpage
\section{Introduction}
In perturbative quantum field theory, the standard renormalization program removes ultraviolet (UV) divergences from all one-particle-irreducible (1PI) Green's functions. In the BPHZ (Bogoliubov-Parasiuk-Hepp-Zimmermann) formulation of renormalization~\cite{Bogoliubov:1957gp,Hepp:1966eg,Zimmermann:1969jj}, and in its minimal subtraction counterpart~\cite{Speer:1974cz,Collins:1974da,Breitenlohner:1975hg,Breitenlohner:1976te,Breitenlohner:1977hr}, this is achieved by providing a finite result diagram by diagram. Every field and parameter of the Lagrangian is assigned a multiplicative renormalization factor, and these are fixed so that each Green's function is finite order by order in perturbation theory.

However, Green's functions themselves are not observables, and the only requirement imposed by physics is that observables are finite~\cite{Dyson:1949ha, tHooft:1973mfk}. Green's functions depend on how the fields are parameterized and, importantly, off-shell Green's functions change under field redefinitions that leave the $S$-matrix invariant~\cite{Chisholm:1961tha,Kamefuchi:1961sb}, see also~\cite[Sections~7.7 \& 10.2]{Weinberg:1995mt}. In the theories we will consider in this work, observables are scattering amplitudes and pole masses of the particles. Consequently, the only physical parameters of these theories are (essential~\cite{Weinberg:1980gg}) coupling constants and masses. Thus, the renormalization of fields is unnecessary and merely ensures finiteness of quantities that are never observed. As an interesting consequence, the textbook renormalization of Quantum Electrodynamics (QED) with four counterterms~\cite{Weinberg:1995mt,Peskin:1995ev,Schwartz:2014sze} is superfluous and QED can be renormalized to all loop orders using only two counterterms.

In many theories, a hard line between physical and unphysical parameters is unnecessary in practice, and multiplicative renormalization of every parameter is readily available to render every Green's function finite and, as a consequence, every observable as well. The distinction becomes more relevant in theories where counterterms needed to make all Green's functions finite are not present in the Lagrangian. A typical example is loop-induced mixing between fields with identical quantum numbers. Even in a basis where the fields have neither kinetic nor mass mixing in the Lagrangian, loop corrections generate divergent off-diagonal two-point functions. To absorb these divergences, while keeping a canonical kinetic term, we need counterterms of the form
\begin{equation*}
    \frac{\delta\kappa_{ij}}{2}\partial_\mu\Phi_i\partial^\mu\Phi_j\quad\mathrm{and}\quad\frac{\delta{m_{ij}^2}}{2}\Phi_i\Phi_j
\end{equation*}
which do not correspond to any bare parameter in the diagonal Lagrangian. This situation appears already in the Standard Model for $\gamma Z$-mixing~\cite{Denner:2019vbn}, but is also unavoidable in many Standard Model extensions. In models with several Higgs fields, scalar mixing is induced at loop level~\cite{Lee:1973iz,Branco:2011iw,Denner:2018opp,Bijnens:2018rqw}, and in dark photon models for dark matter, kinetic mixing is induced between the photon and $Z$-boson and the dark photon~\cite{Okun:1982xi,Holdom:1985ag,Braam:2011xh,Fabbrichesi:2020wbt,Dittmaier:2023ovi,Forner:2025zbz}. The conventional remedy is to enlarge the set of counterterms by introducing non-diagonal field renormalization matrices together with off-diagonal mass counterterms~\cite{Denner:1990yz,Denner:1991kt,Kniehl:2006bs}. For fermion mixing, fixing the mixing counterterms through off-diagonal field renormalization constants is known to make amplitudes gauge dependent~\cite{Gambino:1998ec,Yamada:2001px,Espriu:2002xv} (with a succinct resolution in~\cite{Denner:2004bm}), and similar care is needed in the definition of scalar mixing angles~\cite{Espinosa:2002cd}. Alternatively, one can work in a basis in which the mixing is described by a parameter of the Lagrangian, such as the gauge basis $(B, W_3)$ in the Standard Model, a basis with kinetic mixing for abelian gauge fields~\cite{delAguila:1988jz,Babu:1997st,Fonseca:2011vn} and in dark photon models~\cite{Forner:2025zbz}, or a basis with off-diagonal mass terms for scalars~\cite{Bijnens:2018rqw}. In the Standard Model, the field renormalization of the mass eigenstates $(\gamma, Z)$ is non-symmetric~\cite{Denner:2019vbn}, and its antisymmetric part is the counterterm of the weak mixing angle. Without a gauge symmetry, as in the scalar model studied here, this requires an off-diagonal mass parameter that is redundant~\cite{Bijnens:2018rqw}.

In this paper we take a different approach: no extra counterterms are needed. This approach was introduced at one loop for scalar fields in~\cite{Bijnens:2018rqw} and for $U(1)$ gauge bosons in~\cite{Forner:2025zbz}. Building on these works, we formalize the scheme of \emph{minimal renormalization}, where we only renormalize the parameters corresponding to physical observables, prove its consistency to all loop orders and give the counterterms explicitly to two loops, including for a theory with mixing.\footnote{It seems to have been understood from the very beginning of renormalization that not all Green's functions have to be finite after renormalization for the observables to be~\cite{Dyson:1949ha,tHooft:1973mfk,Collins:1984xc}. However, apart from the recent one-loop papers \cite{Bijnens:2018rqw,Forner:2025zbz}, this point of view does not seem to have been pursued to its fullest extent. A related situation occurs in effective field theories, where removing redundant operators by field redefinitions leaves Green's functions and field anomalous dimensions divergent, while the $S$-matrix remains finite~\cite{Manohar:2024xbh}, see also~\cite{Thomsen:2025kka}.} This means that our only requirement for the theories here is that the pole masses and $S$-matrix elements are finite. In this scheme, every amputated Green's function remains divergent, even containing non-local divergences from divergent subgraphs. Nevertheless, these divergences all cancel in the combinations that enter the observables through the LSZ (Lehmann-Symanzik-Zimmermann) theorem~\cite{Lehmann:1954rq}, and the pole masses and amplitudes are made finite by local counterterms.

We first develop this scheme in scalar $\phi^3$ theory in $D=6-2\epsilon$ dimensions. In the textbook treatment, the field is renormalized from the outset and it is not made explicit how the observables become finite also without this step. Here, we therefore follow the minimal renormalization scheme explicitly to two loops. Even though Green's functions remain divergent, we show that the pole mass and three-point amplitude can be made finite with only two counterterms. We then formalize the scheme and prove its validity to all loop orders.

Next, we consider the generalization to two scalar fields with cubic interaction in six dimensions. Even though we work in a diagonal field basis, these fields mix at loop level. Making all Green's functions finite would require either counterterms that do not correspond to any parameter in the Lagrangian, or a mass-dependent, non-symmetric field renormalization under which the field basis rotates during renormalization group (RG) evolution, whereas the minimal renormalization scheme needs only the counterterms for the two masses and four couplings. The all-order renormalizability proof carries over with the appropriate generalizations, most importantly generalizing the LSZ formula for mixing~\cite{Amoros:2001cp}. As already observed at one loop in~\cite{Bijnens:2018rqw}, for two fields the coupling counterterms and renormalization group equations (RGEs) depend on the mass ratio $m_1^2/m_2^2$, reflecting the mixing on the legs, while the field basis is unchanged under RG evolution.

This paper is organized as follows. In~\cref{sec:phi3} we introduce the minimal renormalization scheme for $\phi^3$ theory, give the explicit two-loop results, compare them with the standard minimal subtraction (MS) scheme, and discuss the renormalization group equations and pole consistency. In~\cref{sec:formalization phi3} we formalize the scheme and prove that pole masses and $S$-matrix elements are finite to all loop orders. In~\cref{sec: double phi3} we extend the construction to the theory of two scalar fields, give the counterterms to two loops, and prove renormalizability to all orders. The integrals used in the calculations are collected in \cref{sec:appendix}.

\section{Minimal renormalization of $\phi^3$ theory}\label{sec:phi3}
We consider  the Lagrangian of $\phi^3$ theory,
\begin{align}\label{eq: lagrangian phi3}
    \mathcal{L} = \frac{1}{2}\partial_\mu \phi_0 \partial^\mu \phi_0 - \frac{1}{2} m_0^2 \phi_0^2 - \frac{\lambda_0}{3!} \phi_0^3 - h_0 \phi_0 \,,
\end{align}
in $D=6-2\epsilon$ space-time dimensions. The standard way of renormalizing this theory is to introduce four renormalization constants by rescaling the field $\phi_0$, mass $m^2_0$, coupling $\lambda_0$, and tadpole term $h_0$.
However, from a physical point of view, the only parameters that require renormalization are the two physical ones: the mass and the coupling. Following~\cite{Bijnens:2018rqw}, we refer to this way of renormalizing quantum field theories as the \emph{minimal scheme} (or \emph{minimal renormalization}), in the sense of introducing a minimal number of renormalization constants equal to the number of physical parameters. For convenience we fix $h_0$ by requiring $\bra{\Omega}\phi_0\ket{\Omega}=0$, such that all tadpole terms vanish.
In this section, we explain in detail how minimal renormalization works in $\phi^3$ theory and give explicit results to two loops.

First, we expand the bare physical parameters 
\begin{equation*}
    m_0^2= Z_{m^2} m^2 = m^2+\delta_{m^2}\,,\qquad \lambda_0=\mu^\epsilon Z_\lambda \lambda=\mu^\epsilon(\lambda+\delta_\lambda)\,,
\end{equation*}
and we do not renormalize the field. Instead, we use minimal subtraction (MS) to make the pole mass and 3-point amplitude finite directly, while the Green's functions remain divergent. 

The physical mass, or pole mass $m_P$, is determined by the pole of the connected two-point function
\begin{align}\label{eq:2pt function}
    G(p^2,m^2)=\frac{i}{p^2-m^2+\Pi(p^2,m^2)} \xrightarrow[p^2\to m_P^2]{} \frac{i R}{p^2-m_P^2}+\mathrm{regular}\,,
\end{align}
i.e. $m_P$ is defined as the solution of
\begin{align}
    \left.\left[p^2-m^2 + \Pi(p^2,m^2)\right]\right|_{p^2=m_P^2}=0\,,
\end{align}
where $\Pi$ is the renormalized 1PI two-point function. We will solve this equation order by order in the coupling constant, writing $m_P^2=m^2+\Delta m^2$, where $\Delta m^2$ is finite since both the renormalized mass $m$ and the pole mass $m_P$ are. The pole mass equation is now
\begin{equation}\label{eq: pole equation delta}
    \Delta m^2+\Pi(m^2+\Delta m^2,m^2)=0\,,
\end{equation}
and expanding gives
\small
\begin{equation*}\label{eq:pi expansion}
    \Pi(m^2+\Delta m^2,m^2)=\Pi(m^2,m^2)+\Delta m^2\left.\frac{\partial}{\partial p^2}\Pi(p^2,m^2)\right|_{p^2=m^2}+\frac{(\Delta m^2)^2}{2}\left.\frac{\partial^2}{(\partial p^2)^2}\Pi(p^2,m^2)\right|_{p^2=m^2}+\cdots
\end{equation*}\normalsize
Throughout this work, when we expand a quantity $X$ in the loop order $L$, we write $X^{[L]}$ for its $L$-loop contribution. Of course, this is equivalent to the expansion in the small coupling $\lambda$, and the scaling with the coupling at any loop order is determined from the scaling at tree level, $X^{[L]}\sim \lambda^{2L} X^{[0]}$.

Then, expanding \cref{eq: pole equation delta} in the loop order, we find
\small
\begin{equation}
    \sum_{k=1}^\infty (\Delta m^{2})^{[k]}+\sum_{k=1}^{\infty}\Pi^{[k]}(m^2,m^2)+\left(\sum_{k=1}^\infty (\Delta m^{2})^{[k]}\right)\left(\sum_{k=1}^\infty \left.\frac{\partial}{\partial p^2}\Pi^{[k]}(p^2,m^2)\right|_ {p^2=m^2}\right)+ \cdots = 0 \,,
\end{equation}\normalsize
where the terms in $\cdots$ start at three loops. Solving this for the first two loop orders we find
\begin{equation}
    \begin{split}
        \lambda^2:&\qquad (\Delta m^{2})^{[1]}=-\Pi^{[1]}(m^2,m^2),\\
        \lambda^4:&\qquad (\Delta m^{2})^{[2]}=-\Pi^{[2]}(m^2,m^2)+\Pi^{[1]}(m^2,m^2)\left.\frac{\partial}{\partial p^2}\Pi^{[1]}(p^2,m^2)\right|_{p^2=m^2}.
    \end{split}\label{eq:polemass to 2loops}
\end{equation}
One can then use the counterterm $\delta_{m^2}$ to make the quantities $(\Delta m^{2})^{[k]}$, and hence the pole mass, finite.

The factor $R$ in \cref{eq:2pt function} is defined as the residue at the pole mass, i.e.
\begin{equation*}
    R=\lim_{p^2\to m_P^2}-i(p^2-m_P^2)G(p^2,m^2)\,.
\end{equation*}
By Taylor expanding the denominator $p^2-m^2+\Pi(p^2,m^2)$ around $p^2=m_P^2$ we find
\begin{equation}
    R=\frac{1}{1+\left.\frac{\partial}{\partial p^2}\Pi(p^2,m^2)\right|_{p^2=m_P^2}}\,,
\end{equation}
which is valid to all loop orders. Using again the expansions given above, we can expand $R$ as
\small
\begin{equation}
\begin{split}
R=1&-\left.\frac{\partial}{\partial p^2}\Pi^{[1]}(p^2,m^2)\right|_{p^2=m^2}+\Bigg(\left[\left.\frac{\partial}{\partial p^2}\Pi^{[1]}(p^2,m^2)\right|_{p^2=m^2}\right]^2-\left.\frac{\partial}{\partial p^2}\Pi^{[2]}(p^2,m^2)\right|_{p^2=m^2} \\
&+\Pi^{[1]}(m^2,m^2)\left.\frac{\partial^2}{(\partial p^2)^2}\Pi^{[1]}(p^2,m^2)\right|_{p^2=m^2}\Bigg)+ \cdots=:1+R^{[1]}+R^{[2]} + \cdots\,.
\end{split}
\end{equation}\normalsize
Note that since we do not have a counterterm proportional to $p^2$, $\Pi^{[k]}(p^2,m^2)$ is divergent. It is only the combinations contributing to the pole mass, evaluated at $p^2=m^2$, that are finite. Note in particular that also $R$ is divergent since it receives contributions from derivatives of the self-energy.
We will see that, in the matrix elements, the divergences of $R$ combine with those of the amputated three-point function such that the remaining divergence is a pure pole, which is absorbed by the coupling counterterm $\delta_\lambda$.

For $n$-particle scattering, the LSZ theorem tells us that the $n$-point matrix element is given by
\begin{equation}
    i\mathcal{M}_n=\left(\sqrt{R}\right)^{n}\Gamma_{n}(p^2,m^2)|_{p^2=m_P^2}\,,
\end{equation}
where $\Gamma_{n}$ is the amputated $n$-point Green's function. Explicitly for three points, we get
\begin{equation*}    i\mathcal{M}_3=R^{3/2}\Gamma_3\big|_{p^2=m_P^2}\quad \mathrm{with}\quad
    R^{3/2}=1+\frac{3}{2}R^{[1]}+\left(\frac{3}{2}R^{[2]}+\frac{3}{8}(R^{[1]})^2\right)+\cdots\,.
\end{equation*}
With the procedure outlined here, we will now renormalize this theory explicitly to two loops.
\subsection{Explicit results to two loops}\label{sec:phi3 to 2loops}
At one loop, the correction to the pole mass is
\begin{equation*}
  (\Delta m^2)^{[1]}=-\Pi^{[1]}(m^2,m^2)
  =\frac{-\lambda^2}{2(4\pi)^3}\left(-\frac{5m^2}{6\epsilon}-\frac{5m^2}{6}\,L
   -\frac{17m^2}{9}+\frac{\sqrt3\,\pi}{6}\,m^2+\mathcal O(\epsilon)\right)+\delta^{[1]}_{m^2},
\end{equation*}
where $  L=\log(4\pi)-\gamma_E+\log(\mu^2/m^2).$ This fixes the mass counterterm
\begin{equation}\label{eq: mass counterterm one-loop}
    \delta_{m^2}^{[1]}=\frac{\lambda^2m^2}{(4\pi)^3}\left(\frac{-5}{12\epsilon}\right).
\end{equation}
However, with this counterterm, $\Pi^{[1]}(p^2)$ is still divergent in $D=6$ dimensions. In fact, we have
\begin{equation*}
    i\Pi^{[1]}(p^2)=\frac{i\lambda^2}{2(4\pi)^3}\left(\frac{1}{\epsilon}\frac{p^2-m^2}{6}+\mathcal{O}(\epsilon^0)\right).
\end{equation*}
Here we note two things: first, the singular part vanishes when $p^2=m^2$, and second, the divergent piece is an inverse tree-level propagator.

To find the coupling counterterm we first compute the one-loop contribution to $R$,
\begin{equation*}
  R^{[1]}=\frac{\lambda^2}{(4\pi)^3}\left(-\frac{1}{12\epsilon}-\frac{L}{12}
   +\frac{\sqrt3\,\pi}{12}-\frac{17}{36}+\mathcal O(\epsilon)\right),
\end{equation*}
so we get the matrix element
\begin{equation}
\begin{split}
    i\mathcal{M}_3=R^{3/2}\Gamma_3|_{p^2=m_P^2}
    =-i\mu^\epsilon\lambda-\frac{i\mu^\epsilon\lambda^3}{2(4\pi)^3}\left(\frac{1}{\epsilon}+L+T\right)+\frac{i\mu^\epsilon\lambda^3}{(4\pi)^3}\frac{1}{8\epsilon}-i\mu^\epsilon\delta_\lambda^{[1]}+\mathcal{O}(\lambda^5)
\end{split}
\end{equation}
with $T$ defined in Appendix~\ref{sec:appendix}. The matrix element is made finite with the coupling counterterm
\begin{equation}\label{eq: one-loop coupling counterterm}
    \delta_\lambda^{[1]}=\frac{\lambda^3}{(4\pi)^3}\left(\frac{-3}{8\epsilon}\right),
\end{equation}
which concludes the computation of the counterterms at one-loop level.

For the two-loop contribution to the pole mass, $(\Delta m^{2})^{[2]}$, we use \cref{eq:polemass to 2loops} and find
\begin{align*}
    (\Delta m^{2})^{[2]}=\frac{\lambda^4m^2}{(4\pi)^6}\left( \frac{97}{432 \epsilon}-\frac{35}{144 \epsilon^2}\right) + \delta_{m^2}^{[2]} + \text{finite}\,,
\end{align*}
which fixes the mass counterterm at two loops as
\begin{align}\label{eq: mass counterterm two-loop}
    \delta_{m^2}^{[2]} = \frac{\lambda^4 m^2}{(4\pi)^6} \left(\frac{35}{144\epsilon^2} - \frac{97}{432\epsilon}\right)\,.
\end{align}
The $R$-factor evaluates to
\begin{equation*}
  R^{[2]}=\frac{\lambda^4}{(4\pi)^6}\left(\frac{5}{144\epsilon^2}
   +\frac{2L+7-2\sqrt3\,\pi}{288\,\epsilon}\right)+\text{finite}
\end{equation*}
and is divergent, as already noted at one-loop order. Again, plugging it into the LSZ theorem together with the amputated three-point function, we find that the remaining divergences,
\begin{align}
    i\mathcal{M}_3^{[2]} = \frac{i\mu^\epsilon\lambda^5}{(4\pi)^6} \left(-\frac{125}{576 \epsilon}+\frac{27}{128 \epsilon^2}\right) - i\mu^\epsilon \delta_\lambda^{[2]}+\text{finite}\,,
\end{align}
are pure poles with rational coefficients and can be absorbed through the coupling counterterm
\begin{align}\label{eq: two-loop coupling counterterm}
     \delta_{\lambda}^{[2]} = \frac{\lambda^5}{(4\pi)^6} \left(\frac{27}{128\epsilon^2}-\frac{125}{576\epsilon}\right)\,.
\end{align}
Hence, we see explicitly to two loops that the pole mass and three-point amplitude can be rendered finite without introducing a field renormalization constant. We will see that this extends to all $n$-point amplitudes and all loop orders in \cref{sec:formalization phi3}. First, however, we compare the results of this section with the standard MS scheme. 
\subsection{Relation to the standard MS scheme}\label{sec:comp MS scheme} 
In the standard MS scheme, also the field is renormalized in addition to the mass and coupling, making all Green's functions finite. First, we argue that the renormalized mass and coupling of the two schemes coincide. Then, we show explicitly to two loops that the pole mass and the three-point amplitude agree. This comparison is the basis of the all-order proof in Section~\ref{sec:formalization phi3}.

In the standard MS scheme, one defines
\begin{align*}
    \phi_0 = \sqrt{Z_{MS}} \phi\,, \quad m_0^2 = Z_{m^2,MS} m^2 \,, \quad \lambda_0 = \mu^\epsilon Z_{\lambda,MS} \lambda
\end{align*}
and the counterterms
\begin{align}\label{eq:MS CT}
    \delta_{MS} = (Z_{MS}-1)\,, \quad \delta_{m^2,MS} = (Z_{MS} Z_{m^2,MS} -1) m^2 \,, \quad \delta_{\lambda,MS} = (Z_{MS}^{3/2}Z_{\lambda,MS}-1)\lambda\,.
\end{align}
In both schemes we start from the same bare theory, with the same bare parameters, and they differ only in how these are expressed through renormalized quantities. The pole mass and the amplitude are functions of $m_0^2$ and $\lambda_0$ only, and hence do not depend on the normalization of the field. Since they are finite when expressed through the MS-renormalized mass and coupling, the choice $m^2+\delta_{m^2}=Z_{m^2,MS}m^2$, $\lambda+\delta_\lambda=Z_{\lambda,MS}\lambda$ satisfies all requirements of the minimal scheme. Conversely, these requirements fix the counterterms uniquely: if two choices of pure-pole counterterms both render the observables finite, the corresponding renormalized masses (and couplings) are related by a factor that is finite and, at the same time, of the form $1+{}$pure poles in $\epsilon$, hence equal to one. We therefore have
\begin{equation}
\begin{aligned}
    Z_{m^2,MS} &= Z_{m^2}\,,\qquad& Z_{\lambda,MS} &= Z_\lambda\,.
\end{aligned}
\label{eq:CT relations}
\end{equation}
Note that, while the relations between the bare and renormalized mass and coupling are the same in both schemes, the mass and coupling counterterms, as defined above, are different since they also receive contributions from the field renormalization. It is these contributions that cancel on the level of the pole mass and amplitudes, which is the manifestation of their independence of the choice of field coordinate.

Expressing \cref{eq:CT relations} in terms of counterterms and expanding to two loop order, it implies
\begin{equation}
\begin{aligned}
    \delta_{m^2}^{[1]} &= \delta_{m^2,{MS}}^{[1]} -\delta_{MS}^{[1]} m^2 \,,\qquad &\delta_{m^2}^{[2]} &= \delta_{m^2,MS}^{[2]} -\delta_{MS}^{[2]} m^2 - \delta_{MS}^{[1]} \left( \delta_{m^2,MS}^{[1]} -\delta_{MS}^{[1]} m^2 \right)\,,\\
    \delta_{\lambda}^{[1]} &= \delta_{\lambda,MS}^{[1]} - \frac{3}{2}\lambda\,\delta_{MS}^{[1]}\,, &\delta_{\lambda}^{[2]} &= \delta_{\lambda,MS}^{[2]} - \frac{3}{2}\lambda\,\delta_{MS}^{[2]} - \frac{3}{2}\delta_{MS}^{[1]}\left(\delta_{\lambda,MS}^{[1]} - \frac{5}{4} \lambda \,\delta_{MS}^{[1]}  \right)  \,.
\end{aligned}
\label{eq:comparison CT}
\end{equation}
These relations have a simple interpretation. \cref{eq:MS CT,eq:CT relations} show that the minimal-scheme mass and coupling counterterms are the $\mathrm{MS}$ ones with a factor $Z_\mathrm{MS}^{-1/2}$ attached to each of their legs.

We can now go back to the computation in the minimal scheme and rewrite the minimal scheme quantities $\Pi, \Gamma, R$ in terms of the MS field counterterm $\delta_{MS}$, and $\Pi_{\text{MS}}, \Gamma_{\text{MS}}, R_{\text{MS}}$, which are computed with the MS counterterms. We find
\begin{alignat}{2}
    \Pi^{[1]} &= \Pi_{\text{MS}}^{[1]} - \delta_{MS}^{[1]} (p^2-m^2)\,,\quad
    &\Pi^{[2]} &= \Pi_{\text{MS}}^{[2]} -\delta_{MS}^{[1]}\Pi_{\text{MS}}^{[1]}  + \left( \left(\delta_{MS}^{[1]}\right)^2-\delta_{MS}^{[2]}\right) (p^2-m^2)\,, \nonumber\\
    R^{[1]} &= R_{\text{MS}}^{[1]} + \delta_{MS}^{[1]}\,, 
    & R^{[2]} &= R_{\text{MS}}^{[2]} + \delta_{MS}^{[2]} + R_{\text{MS}}^{[1]} \delta_{MS}^{[1]}\,, \nonumber\\
    \Gamma^{[1]}_3 &= \Gamma_{3,\text{MS}}^{[1]} + \frac{3}{2}i\mu^\epsilon\lambda\, \delta_{MS}^{[1]} \,,
    &\Gamma^{[2]}_3 &= \Gamma_{3,\text{MS}}^{[2]} - \frac{3}{2}\, \delta_{MS}^{[1]} \Gamma_{3,\text{MS}}^{[1]} - \frac{3}{2}i\mu^\epsilon\lambda\left(\frac{5}{4} \left(\delta_{MS}^{[1]}\right)^2-\delta_{MS}^{[2]}\right)\,.\nonumber
\end{alignat}

Let us now consider the pole mass. For the one-loop correction we find
\begin{equation*}
\begin{split}
    (\Delta m^2)^{[1]} &= - \Pi^{[1]}(m^2,m^2) = - \left( \Pi_{\text{MS}}^{[1]} - \delta_{MS}^{[1]} (p^2-m^2)\right)\Big|_{p^2=m^2}\\
    &= - \Pi_{\text{MS}}^{[1]}(m^2,m^2) = (\Delta m^2)^{[1]}_{MS}\,,
\end{split}
\end{equation*}
i.e. we find the same in both schemes since the difference of the self-energies in the two schemes vanishes at $p^2=m^2$. Similarly, at two loops
\begin{align*}
    (\Delta m^2)^{[2]} &= (\Delta m^2)^{[2]}_{MS} - \left( \left(\delta_{MS}^{[1]}\right)^2-\delta_{MS}^{[2]}\right) (p^2-m^2)\Big|_{p^2=m^2} = (\Delta m^2)^{[2]}_{MS}\,.
\end{align*}

Finally, let us consider the three-point amplitude. Expanding around the pole mass and in the coupling, we obtain
\begin{equation*}
    \begin{split}
        i\mathcal{M}_3 
    =\left( 1+ R^{[1]}+ R^{[2]}\right)^{3/2}\left( -i\mu^\epsilon\lambda+\Gamma_3^{[1]}+(\Delta m^2)^{[1]}\,\frac{\partial}{\partial p^2}\Gamma_3^{[1]}+\Gamma_3^{[2]}\right)\Big|_{p^2=m^2}\,,
    \end{split}
\end{equation*}
where we again rewrote all quantities from the minimal scheme in terms of the standard MS scheme. At one and two loops, respectively, we obtain
\begin{equation}
    \begin{split}
        i\mathcal{M}_3^{[1]} &=  \Gamma_{3,\text{MS}}^{[1]} -\frac{3}{2}i\mu^\epsilon\lambda R_{\text{MS}}^{[1]}\,,\\
    i\mathcal{M}_3^{[2]} &= (\Delta m^2)^{[1]}\,\frac{\partial}{\partial p^2}\Gamma_{3,MS}^{[1]}+\Gamma_{3,\text{MS}}^{[2]} + \frac{3}{2} \Gamma_{3,\text{MS}}^{[1]} R_{\text{MS}}^{[1]} - \frac{3}{2} i\mu^\epsilon\lambda R_{\text{MS}}^{[2]} - \frac{3}{8}i\mu^\epsilon\lambda \left(R_{\text{MS}}^{[1]}\right)^2\,.
    \end{split}
\end{equation}
These results are equivalent to expanding the resummed formula
\begin{align}
    i\mathcal{M}_3 =  R^{3/2} \Gamma_3\Big|_{p^2=m_P^2} = R_{\text{MS}}^{3/2} \Gamma_{3,\text{MS}}\Big|_{p^2=m_P^2} = i\mathcal{M}_{3,\text{MS}}
\end{align}
to two loops. We have thus shown explicitly to two loops that, even though the amputated Green's functions are divergent in the minimal scheme, both schemes equivalently remove the divergences in the physical pole mass and the three-point amplitude. As we show in \cref{sec:formalization phi3}, the same is true for higher-multiplicity amplitudes and to all loop orders. First, in the next subsection, we derive the RGEs to two loops in the minimal scheme, and show that the pole consistency equations are satisfied.

\subsection{Renormalization group equations and pole consistency}\label{sec:RGE and pole consistency}
Demanding that the bare coupling and mass are $\mu$-independent gives us the renormalization group equations
\begin{equation}
    \begin{aligned}
        \mu\frac{d}{d\mu}\lambda_0&=0\iff\beta(\lambda):=\mu\frac{d}{d\mu}\lambda=\frac{-\epsilon \lambda-\epsilon\delta_\lambda}{1+\frac{\partial}{\partial \lambda}\delta_\lambda}\,,\\
    \mu\frac{d}{d\mu}\log m_0^2&=0\iff \gamma_{m^2}(\lambda):=\mu\frac{d}{d\mu}\log m^2=-\beta\frac{\frac{\partial}{\partial \lambda}\delta_{m^2}}{m^2+\delta_{m^2}}\,.
    \end{aligned}
\end{equation}
Using the counterterms from \eqref{eq: one-loop coupling counterterm} and \eqref{eq: two-loop coupling counterterm} we get the two-loop beta function
\begin{equation}
    \beta=-\epsilon \lambda+\frac{\lambda^3}{(4\pi)^3}\left(\frac{-3}{4}\right)+\frac{\lambda^5}{(4\pi)^6}\left(\frac{-125}{144}\right)\,,
\end{equation}
and using the counterterms \eqref{eq: mass counterterm one-loop} and \eqref{eq: mass counterterm two-loop} we get the anomalous dimension
\begin{equation}
    \gamma_{m^2}=\frac{\lambda^2}{(4\pi)^3}\left(\frac{-5}{6}\right)+\frac{\lambda^4}{(4\pi)^6}\left(\frac{-97}{108}\right).
\end{equation}
Both $\beta$ and $\gamma_{m^2}$ agree with the results obtained in the MS scheme~\cite{Macfarlane:1974vp,deAlcantaraBonfim:1981sy,Gracey:2015tta,Kompaniets:2021hwg}, as guaranteed by~\cref{eq:CT relations}. Furthermore, if we substitute
\begin{equation*}
    \delta_\lambda=\sum_{j=1}^\infty\frac{A_j(\lambda)}{\epsilon^j},\qquad\delta_{m^2}=m^2\sum_{j=1}^\infty\frac{B_j(\lambda)}{\epsilon^j},\qquad \widehat{\beta}(\lambda):=\beta(\lambda)+\epsilon \lambda 
\end{equation*}
into the RGEs,  we get 't Hooft's consistency conditions~\cite{tHooft:1973mfk}
\begin{equation}
\begin{alignedat}{3}
\widehat{\beta}&=\left(\lambda\frac{\partial}{\partial \lambda}-1\right)A_1,\qquad &\left(\lambda\frac{\partial}{\partial \lambda}-1\right)A_{k+1}&=\widehat{\beta}\frac{\partial A_k}{\partial \lambda}\quad & \mathrm{for}\quad k\ge 1,\\
\gamma_{m^2}&=\lambda\frac{\partial}{\partial \lambda}B_1,\qquad &\lambda\frac{\partial}{\partial \lambda}B_{k+1}&=\left(\widehat{\beta}\frac{\partial}{\partial \lambda}+\gamma_{m^2}\right)B_k\quad &\mathrm{for}\quad k\ge 1,
\end{alignedat}
\end{equation}
which we can verify explicitly to two loops, i.e.\ for $k=1$, as was done in the MS scheme in~\cite{Macfarlane:1974vp}.

\section{Formalizing the minimal scheme}\label{sec:formalization phi3}
In standard BPHZ renormalization, all non-local divergences that can appear from subgraphs are subtracted on the level of individual diagrams. The overall divergence of a Green's function is then guaranteed to be local and can therefore be subtracted by a counterterm with polynomial dependence in the masses and external momenta. This story is different in the minimal scheme, where individual Green's functions and the LSZ factors contain divergences from subgraphs. However, these cancel in the calculation of the pole mass and $S$-matrix elements such that they can be made finite with local counterterms. The proof of renormalizability in this scheme is a straightforward generalization of the two-loop comparison with the MS scheme of \cref{sec:comp MS scheme}.

With the Lagrangian of \cref{eq: lagrangian phi3},
\begin{equation*}
        \mathcal{L} = \frac{1}{2}\partial_\mu \phi_0 \partial^\mu \phi_0 - \frac{1}{2} m_0^2 \phi_0^2 - \frac{\lambda_0}{3!} \phi_0^3 - h_0 \phi_0 \,
\end{equation*}
we define the minimal renormalization scheme by:
\begin{itemize}
    \item[(M1)] Use dimensional regularization and express the bare physical parameters as
    \begin{equation*}
        m_0^2=m^2+\delta_{m^2}\,,\qquad \lambda_0=\mu^{\epsilon}(\lambda+\delta_\lambda)\,.
    \end{equation*}
    \item[(M2)] The counterterms $\delta_{m^2}$ and $\delta_\lambda$ are formal power series in $\lambda$ with all coefficients being pure poles in $\epsilon$. 
    \item[(M3)] For convenience, we fix $h_0$ order by order by demanding $\bra{\Omega}\phi_0\ket{\Omega}=0$.
    \item[(M4)] Only physical observables, the pole mass $m_P^2$ and the $S$-matrix elements $i\mathcal{M}_n$, are required to be finite.
\end{itemize}
\begin{remark}\label{rem:1}
    (M3) removes all tadpole contributions and we include it here only for convenience. 
    To generalize this scheme to any theory, (M4) is the guiding principle.
\end{remark}
\begin{remark}\label{rem:2}
    In (M4) we require only physical observables to be finite, however, the on-shell three-point amplitude is itself not directly observable as it is not kinematically allowed. In principle, we can push the physical motivation of this scheme further and determine both the pole mass and the three-point amplitude from another observable, the four-point amplitude. 
    Any Green's function has a pole when the total momentum of a subset of external lines goes on the mass-shell of any one-particle state in the theory~\cite[Chapter~10.2]{Weinberg:1995mt}. For the four-point amplitude we get
    \begin{equation*}
        i\cM(\phi_0\phi_0\to\phi_0\phi_0)=\frac{-i\cM(\phi_0\phi_0\to\phi_0)^2}{s-m_P^2}+\mathrm{regular}\quad \mathrm{as}\ s\to m_P^2\,,
    \end{equation*}
    where $s$ is the center of mass energy.
    By requiring the pole at $s\to m_P^2$ to be at a finite location and to have a finite residue, we obtain the same constraints as before: a finite pole mass and a finite three-point amplitude. The difference now is that these are attained from a kinematically allowed observable (and in principle measurable) amplitude.
\end{remark}
In the standard MS scheme from the previous section we have the counterterm Feynman rules
\begin{equation}\label{eq:MS ct}
    i(\delta_{MS}p^2-\delta_{m^2,MS})\,,\qquad -i\mu^{\epsilon}\delta_{\lambda,MS}
\end{equation}
and we write
\begin{align*}
    \delta_X = \sum_L \delta_X^{[L]}
\end{align*}
where $\delta_X^{[L]}$ is the $L$-loop contribution. By definition, the quantities in \cref{eq:MS ct} are, with opposite sign, the local divergences of the two- and three-point functions, respectively, that remain after all subdivergences have been subtracted by the counterterm graphs of lower order. The fact that adding these Feynman rules to the standard ones renders all Green's functions finite is equivalent to the renormalizability of $\phi^3$-theory in the MS scheme, which follows from the BPHZ theorem in dimensional regularization~\cite{Collins:1984xc}. At one loop, the graphs have no subdivergences, and their local divergences are subtracted by $\delta^{[1]}_{MS},\, \delta^{[1]}_{m^2,MS},\, \delta^{[1]}_{\lambda,MS}$. At $L+1$ loops, the counterterm graphs of lower order cancel all subdivergences, including overlapping ones, and the remaining overall divergence is local and is subtracted by $\delta^{[L+1]}_{MS},\, \delta^{[L+1]}_{m^2,MS},\, \delta^{[L+1]}_{\lambda,MS}$. In the following, we use this result and map the minimal scheme onto the MS scheme. Every quantity expressed in the MS scheme will carry a subscript $MS$, and minimal scheme quantities will carry no extra subscripts. 

Insertions of counterterms in the MS scheme can be resummed to give the effective Feynman rules
\begin{equation}\label{eq: resummed rules MS}
-i \mu^\epsilon g_{MS}=-i\mu^\epsilon(\lambda+\delta_{\lambda,{MS}})\,, \qquad
    \pi_{MS}(q^2)=\frac{i}{(1+\delta_{MS})q^2-(m^2+\delta_{m^2, MS})}\,,
\end{equation}
for the coupling and propagator, respectively.
Using these two Feynman rules is equivalent to adding the counterterm Feynman rules to the standard ones, and thus yields fully finite Green's functions directly. We can repeat the same exercise in the minimal scheme and resum counterterm insertions, which leads to the Feynman rules
\begin{equation}\label{eq: resummed rules minimal}
    -i \mu^\epsilon g=-i\mu^\epsilon(\lambda+\delta_\lambda)\,, \qquad
    \pi(q^2)=\frac{i}{q^2-(m^2+\delta_{m^2})}\,.
\end{equation}
Since the field is not renormalized in the minimal scheme, these are simply the bare Feynman rules, $\mu^\epsilon g=\lambda_0$ and $\pi(q^2)=i/(q^2-m_0^2)$. In contrast, $g_{MS}$ and $\pi_{MS}$ are the coupling and propagator of the renormalized field $\phi=Z_{MS}^{-1/2}\phi_0$, i.e. $\mu^\epsilon g_{MS}=Z_{MS}^{3/2}\lambda_0$ and $\pi_{MS}(q^2)=iZ_{MS}^{-1}/(q^2-m_0^2)$. The two sets of Feynman rules are related by
\begin{align*}
    \pi_{MS}(q^2) = \frac{1}{1+\delta_{MS}} \pi(q^2)\,, \qquad g_{MS} = (1+\delta_{MS})^{3/2} g\,,
\end{align*}
which is equivalent to the relations between the counterterms in Section~\ref{sec:comp MS scheme},
\begin{equation}\label{eq: counterterm relation new}
    (m^2+\delta_{m^2})=\frac{m^2+\delta_{m^2,MS}}{1+\delta_{MS}}\,,\qquad (\lambda+\delta_\lambda)=(\lambda+\delta_{\lambda,MS})(1+\delta_{MS})^{-3/2}\,.
\end{equation}
Furthermore, we denote by $\widetilde{\Pi}_{MS}$ and $\widetilde{\Pi}$ the sums of 1PI graphs computed with the Feynman rules \eqref{eq: resummed rules MS} and \eqref{eq: resummed rules minimal}, respectively, such that $\Pi_{MS}=\widetilde{\Pi}_{MS}+\delta_{MS}p^2-\delta_{m^2,MS}$ and $\Pi=\widetilde{\Pi}-\delta_{m^2}$.

We now denote by $\cI_G(\pi_X,g_X)$ a Feynman integral for a connected 1PI graph $G=(I,V)$ with external legs $E$ and internal edges $I$, where the internal edges have propagators $\pi_X$ and vertices $V$ have couplings $-i\mu^\epsilon g_X$.

Then, it follows directly for every connected 1PI graph $G$ with $|E|\ge 2$ external legs that
\begin{equation*}
    \cI_G(\pi_{MS},g_{MS}) = Z_{MS}^{|E|/2}\cI_G(\pi,g)\,.
\end{equation*}
Since this identity is true on the level of graphs we get immediately for the amputated Green's functions
\begin{equation}\label{eq:Gamma relation min and MS}
    \Gamma_{n,MS}=Z_{MS}^{n/2}\Gamma_n\,.
\end{equation}
From the relation of the counterterms in the two schemes in \eqref{eq: counterterm relation new}, it is clear that $\delta_{m^2}/m^2$ and $\delta_\lambda$ are unique pure-pole expansions in $\epsilon$ with no explicit dependence on the mass, external momenta, or $\mu$.

We stress here that according to \cref{eq:Gamma relation min and MS}, all amputated Green's functions remain divergent in this scheme, with the crucial property that their divergences factorize into one factor $Z_{MS}^{1/2}$ per external leg. This is an identity between formal power series in the couplings and thus holds order by order. As we will show now, this implies that the physical observables are finite in the minimal scheme, even though computed from divergent Green's functions. 

The pole mass in the MS scheme is the value $p^2=m_P^2$ such that
\begin{equation*}
    (1+\delta_{MS})m_P^2-(m^2+\delta_{m^2,{MS}})+\widetilde{\Pi}_{MS}(m_P^2)=0\,,
\end{equation*}
i.e. the renormalized inverse two-point function vanishes on the pole mass. Since the two-point function in the MS scheme is finite, the pole mass is manifestly finite as well. Factorizing out $Z_{MS}=1+\delta_{MS}$ (which is non-zero), we get
\begin{equation*}
    Z_{MS}\left(m_P^2-(m^2+\delta_{m^2})+\widetilde{\Pi}(m_P^2)\right)=0
\end{equation*}
which is the pole mass equation in the minimal scheme. It has the same finite solution $m_P^2$ as in the MS scheme. 

Let $R_{MS}$ be the residue of the two-point function at $p^2=m_P^2$ in the MS-scheme, then
\begin{equation*}
    \begin{split}
        R_{MS}&=\frac{1}{\frac{\partial}{\partial p^2}\left.\left((1+\delta_{MS}) p^2-(m^2+\delta_{m^2,{MS}})+\widetilde{\Pi}_{MS}(p^2)\right)\right|_{p^2=m_P^2}}\\
    &=Z_{MS}^{-1}\frac{1}{1+\left.\frac{\partial}{\partial p^2}\widetilde{\Pi}(p^2)\right|_{p^2=m_P^2}}=Z_{MS}^{-1}R\,.
    \end{split}
\end{equation*}
Thus, it follows for the $n$-point matrix element that
\begin{equation}
i\cM_{n,MS}=\left(\sqrt{R_{MS}}\right)^n\Gamma_{n,MS}=\left(\sqrt{R}\right)^n Z_{MS}^{-n/2}Z_{MS}^{n/2}\Gamma_n=\left(\sqrt{R}\right)^n\Gamma_{n} = i\cM_n \,,
\end{equation}
proving that also in the minimal scheme, all matrix elements are finite and equal to the ones computed in the MS scheme.


\section{Extension to double $\phi^3$ theory}\label{sec: double phi3}
In the following, we extend the discussion of the previous sections to a theory with loop-induced mixing. We consider a theory of two real scalar fields with cubic interactions in six dimensions, with the Lagrangian
\begin{equation}\label{eq: Lagrangian double phi3}
    \mathcal{L} = \frac{1}{2}\partial_\mu \phi_{i,0} \partial^\mu \phi_{i,0} - \frac{1}{2} m_{i,0}^2 \phi_{i,0}^2 - \frac{\lambda_{ijk,0}}{3!} \phi_{i,0}\phi_{j,0}\phi_{k,0} - h_{i,0} \phi_{i,0}\,.
\end{equation}
Here, $i,j,k$ are each summed over the values $1,2$, and $\lambda_{ijk}$ is fully symmetric so the interaction term can be expanded as
\begin{equation*}
    -\frac{\lambda_{112}}{2}\phi_{1,0}^2\phi_{2,0}-\frac{\lambda_{122}}{2}\phi_{1,0}\phi_{2,0}^2-\frac{\lambda_{111}}{6}\phi_{1,0}^3-\frac{\lambda_{222}}{6}\phi_{2,0}^3\,.
\end{equation*}
We assume $m_1<m_2<2m_1$, such that both particles are stable and have well-defined asymptotic states, and their masses are non-degenerate. For degenerate masses, the analysis would require methods from degenerate perturbation theory~\cite{Bijnens:2018rqw}. As in the single-field case in \cref{sec:phi3}, the tadpole terms $h_{i,0}$ are fixed by requiring $\bra{\Omega}\phi_{i,0}\ket{\Omega}=0$ and play no further role.

In this theory, the fields mix at loop level and conventional renormalization practices require us to introduce additional counterterms like $(\kappa/2)\partial_\mu\phi_1\partial^\mu\phi_2$ to absorb these off-diagonal divergences. As already stressed in the single-field model, the two-point functions themselves, or any Green's function, are in fact not observables and therefore need not be finite. Hence, we introduce only the counterterms
\begin{equation*}
    m_{1,0}^2=m_1^2+\delta_{1}\,,\qquad m_{2,0}^2=m_2^2+\delta_{2}\,,\qquad \lambda_{ijk,0}=\mu^\epsilon(\lambda_{ijk}+\delta_{ijk})\,,
\end{equation*}
which suffices to make the pole masses and $S$-matrix elements finite.
\begin{remark}
    Since the fields are not renormalized, they are the $\mu$-independent bare fields, and since only diagonal mass counterterms appear, they remain the mass eigenstates at every scale. Thus, the RG evolution does not rotate the field basis, unlike the case when off-diagonal counterterms are introduced.
\end{remark}
Let $P_{ij}$, $i,j=1,2$, be the tree-level Feynman propagators, i.e. $P_{jj}=i/(p^2-m_j^2)$ and $P_{ij}=0,\ i\neq j$, and $i\Pi_{ij}$ the one-particle-irreducible two-point function. The matrix valued connected Green's function is now
\begin{equation*}
    G=P(1-i\Pi P)^{-1}\,.
\end{equation*}
The masses of the particles correspond to the poles of $G$. They are the values $p^2=m_{iP}^2$ where $G^{-1}$ has a zero eigenvalue or, equivalently, they can be found as the solutions of
\begin{equation*}
    \mathrm{det}(G^{-1})=\det\left((1-i\Pi P)P^{-1}\right)=\det(P^{-1}-i\Pi)=0\,.
\end{equation*}
We now want to find the solutions $p^2=m_{iP}^2$ order by order in perturbation theory. For this we write $m_{iP}^2=m_i^2+\Delta m_i^2$, expand in $\Delta m_i^2$ and in the coupling as
\begin{equation*}
    \Delta m_i^2=\sum_{k=1}^\infty\Delta_i^{[k]},\qquad \Pi_{ij}=\sum_{k=1}^\infty\Pi_{ij}^{[k]}\,,
\end{equation*}
where both $\Delta_i^{[k]}$ and $\Pi_{ij}^{[k]}$ go as $\lambda^{2k}$. Then, we find order by order in $\lambda:$
\small
\begin{align*}
    \lambda^0:\quad &(m_i^2-m_1^2)(m_i^2-m_2^2)=0\\
    \lambda^2:\quad &(m_i^2-m_1^2)\left(\Delta_i^{[1]}+\Pi_{22}^{[1]}(m_i^2)\right)+ (m_i^2-m_2^2)\left(\Delta_i^{[1]}+\Pi_{11}^{[1]}(m_i^2)\right)=0\\
    \lambda^4:\quad &(m_i^2-m_1^2)\left(\Delta_i^{[2]}+\Pi_{22}^{[2]}(m_i^2)+\Delta_i^{[1]}\left.\frac{\partial}{\partial p^2}\Pi_{22}^{[1]}(p^2)\right|_{p^2=m_i^2}\right)+\\
    &(m_i^2-m_2^2)\left(\Delta_i^{[2]}+\Pi_{11}^{[2]}(m_i^2)+\Delta_i^{[1]}\left.\frac{\partial}{\partial p^2}\Pi_{11}^{[1]}(p^2)\right|_{p^2=m_i^2}\right)+\\
    &\left(\Delta_i^{[1]}+\Pi_{11}^{[1]}(m_i^2)\right)\left(\Delta_i^{[1]}+\Pi_{22}^{[1]}(m_i^2)\right)-\left(\Pi_{12}^{[1]}(m_i^2)\right)^2=0.
\end{align*}\normalsize
Solving this for $i=1$ we get
\begin{align*}
    \Delta_1^{[1]}&=-\Pi_{11}^{[1]}(m_1^2)\,, \\ \Delta_1^{[2]}&=-\Pi_{11}^{[2]}(m_1^2)+\Pi_{11}^{[1]}(m_1^2)\left.\frac{\partial}{\partial p^2}\Pi_{11}^{[1]}(p^2)\right|_{p^2=m_1^2}+\frac{\left(\Pi_{12}^{[1]}(m_1^2)\right)^2}{m_1^2-m_2^2}\,,
\end{align*}
and similarly for $i=2$.
To calculate the residues, first note that
\begin{equation*}
    G=P(1-i\Pi P)^{-1}=((1-i\Pi P)P^{-1})^{-1}=(P^{-1}-i\Pi)^{-1}\,.
\end{equation*}
Now we define
\begin{equation*}
    -iM=P^{-1}-i\Pi\,,\quad M=\begin{pmatrix}
        p^2-m_1^2+\Pi_{11} & \Pi_ {12}\\
        \Pi_{12} & p^2-m_2^2+\Pi_{22}
    \end{pmatrix}, 
\end{equation*}
such that we can write the connected two-point function as
\begin{equation*}
    G=iM^{-1}=\frac{i}{\det(M)}\begin{pmatrix}
        p^2-m_2^2+\Pi_{22} & -\Pi_{12}\\
        -\Pi_{12} & p^2-m_1^2+\Pi_{11     }
    \end{pmatrix}.
\end{equation*}
We denote the residues of this matrix-valued Green's function at the two poles as
\begin{equation*}
    G_{ij}=\frac{iR_{ij}^{(1)}}{p^2-m_{1P}^2}+\frac{iR_{ij}^{(2)}}{p^2-m_{2P}^2}+\mathrm{regular}\,,
\end{equation*}
so the residues in matrix form are given by
\begin{equation*}
    R^{(k)}=\frac{1}{\left.\frac{\partial}{\partial p^2}\det(M)\right|_{p^2=m_{kP}^2}}\begin{pmatrix}
    m_{kP}^2-m_2^2+\Pi_{22}(m_{kP}^2) & -\Pi_{12}(m_{kP}^2) \\
    -\Pi_{12}(m_{kP}^2) & m_{kP}^2-m_1^2+\Pi_{11}(m_{kP}^2)
    \end{pmatrix}.
\end{equation*}
The residue matrices satisfy $\det(R^{(k)})=0$, i.e., the residue matrices have rank one. This implies that their components are related by $R_{11}^{(k)} R_{22}^{(k)}=(R_{12}^{(k)})^2$. Since they are symmetric, we can write more generally
\begin{align}\label{eq:rank1 rel R}
    R_{ab}^{(k)} R_{kk}^{(k)} = R_{ak}^{(k)} R_{bk}^{(k)}\qquad \text{(no sum over $k$)}\,,
\end{align}
which we will use later. These results for the residues hold to all loop orders.
Expanding around the pole mass $m_{1P}^2$ and in the coupling we get to two loops:
\begin{align*}
    R_{11}^{(1)}&=1-\frac{\partial}{\partial p^2}\Pi_{11}^{[1]}
    -\frac{\partial}{\partial p^2}\Pi_{11}^{[2]}+\left(\frac{\partial}{\partial p^2}\Pi_{11}^{[1]}\right)^2+\Pi_ {11}^{[1]}\frac{\partial^2}{(\partial p^2)^2}\Pi_{11}^{[1]}\\
    &+\frac{2\Pi_{12}^{[1]}\frac{\partial}{\partial p^2}\Pi_{12}^{[1]}}{m_1^2-m_2^2}-\left.\frac{\left(\Pi_{12}^{[1]}\right)^2}{(m_1^2-m_2^2)^2}\right|_{p^2=m_1^2}\,,\\
    R_{12}^{(1)}&=\frac{-1}{m_1^2-m_2^2}\left.\left(\Pi_{12}^{[1]}+\Pi_{12}^{[2]}-\Pi_{11}^{[1]}\frac{\partial}{\partial p^2}\Pi_{12}^{[1]}-\Pi_{12}^{[1]}\frac{\partial}{\partial p^2}\Pi_{11}^{[1]}+\Pi_{12}^{[1]}\frac{\Pi_{11}^{[1]}-\Pi_{22}^{[1]}}{m_1^2-m_2^2}\right)\right|_{p^2=m_1^2}\\
    R_{22}^{(1)}&=\left.\frac{\left(\Pi_{12}^{[1]}\right)^2}{(m_1^2-m_2^2)^2}\right|_{p^2=m_1^2}.
\end{align*}
The residue matrix $R^{(2)}$ is simply given by permuting $1\leftrightarrow2$ everywhere in the above formula.
Now we can turn to the matrix elements. With mixing on the external legs, they are given by \cite{Amoros:2001cp}
\begin{align}\label{eq:M with mixing}
    i\mathcal{M}_{i_1\dots i_n}=&\lim_{p_1^2\to m_{i_1P}^2}\hspace{-5pt}-i(p_1^2-m_{i_1 P}^2)G_{i_1 a_1}(p_1^2)\cdots \lim_{p_n^2\to m_{i_n P}^2}\hspace{-5pt}-i(p_n^2-m_{i_n P}^2)G_{i_n a_n}(p_n^2) \frac{\Gamma_{a_1\dots a_n}}{\sqrt{R_{i_1 i_1}^{(i_1)}\cdots R_{i_n i_n}^{(i_n)}}}\nonumber\\
    =&\frac{R_{i_1a_1}^{(i_1)}\dots R_{i_n a_n}^{(i_n)}}{\sqrt{R_{i_1i_1}^{(i_1)}\dots R_{i_n i_n}^{(i_n)}}}\Gamma_{a_1\dots a_n}\,,
\end{align}
where we sum over the repeated indices $a_1\dots a_n$ and the amputated $n$-point function is evaluated on-shell.
For the three-point matrix element we find in particular
\begin{equation}
    \begin{split}
        i\mathcal{M}_{ijk}= \frac{R_{ia}^{(i)}R_{jb}^{(j)}R_{kc}^{(k)}}{\sqrt{R_{ii}^{(i)}R_{jj}^{(j)}R_{kk}^{(k)}}}\Gamma_{abc}(p_1,p_2,p_3)\,.
    \end{split}
\end{equation}
To do the loop expansion, it is convenient to introduce the notation
\begin{equation*}
    r_a^{(k)}=\frac{R_{ka}^{(k)}}{\sqrt{R_{kk}^{(k)}}}=\delta_{ak}+r_a^{(k)[1]}+r_a^{(k)[2]}+\cdots,\qquad \Gamma_{abc}=-i\mu^\epsilon\lambda_{abc}+\Gamma_{abc}^{[1]}+\Gamma_{abc}^{[2]}+\cdots\,.
\end{equation*}
For the diagonal components of $r$, we then find
\small
\begin{alignat}{2}
    r^{(k)[1]}_k &= -\frac{1}{2}\,\frac{\partial \Pi^{[1]}_{kk}}{\partial p^2}\bigg|_{p^2=m_k^2},&\qquad\qquad r^{(k)[2]}_k = \Bigg[&-\frac{1}{2}\,\frac{\partial \Pi^{[2]}_{kk}}{\partial p^2} 
  +\frac{3}{8}\left(\frac{\partial \Pi^{[1]}_{kk}}{\partial p^2}\right)^{2}
  +\frac{1}{2}\,\Pi^{[1]}_{kk}\,\frac{\partial^2 \Pi^{[1]}_{kk}}{(\partial p^2)^2}\nonumber\\&&&
  +\sum_{\ell\neq k}\left(\frac{\Pi^{[1]}_{k\ell}}{m_k^2-m_\ell^2}\,
  \frac{\partial \Pi^{[1]}_{k\ell}}{\partial p^2}
  -\frac{1}{2}\,\frac{\big(\Pi^{[1]}_{k\ell}\big)^2}{(m_k^2-m_\ell^2)^2}\right)\Bigg]_{p^2=m_k^2}\nonumber
\end{alignat}
\normalsize
and for the off-diagonal components with $a\neq k$ we get
\small
\begin{align}
    r^{(k)[1]}_a &= -\frac{\Pi^{[1]}_{ka}(m_k^2)}{m_k^2-m_a^2},\nonumber \\[6pt]
  r^{(k)[2]}_a &= -\frac{1}{m_k^2-m_a^2}\Bigg[\Pi^{[2]}_{ka}
  -\Pi^{[1]}_{kk}\,\frac{\partial \Pi^{[1]}_{ka}}{\partial p^2}
  -\frac{1}{2}\,\Pi^{[1]}_{ka}\,\frac{\partial \Pi^{[1]}_{kk}}{\partial p^2}
  +\frac{\Pi^{[1]}_{ka}\big(\Pi^{[1]}_{kk}-\Pi^{[1]}_{aa}\big)}{m_k^2-m_a^2}-\sum_{b\neq k,a}\frac{\Pi^{[1]}_{ab}\,\Pi^{[1]}_{bk}}{m_k^2-m_b^2}\Bigg]_{p^2=m_k^2}.\nonumber
\end{align}\normalsize

The three-point matrix elements are now
\begin{equation*}
    \begin{split}
       i\mathcal M^{[0]}_{ijk}&=-i\mu^\epsilon\lambda_{ijk}\,,\\
i\mathcal M^{[1]}_{ijk}&=\Gamma^{[1]}_{ijk}-i\mu^\epsilon\sum_a\Big(r_a^{(i)[1]}\lambda_{ajk}+r_a^{(j)[1]}\lambda_{iak}+r_a^{(k)[1]}\lambda_{ija}\Big)\,,\\
i\mathcal M^{[2]}_{ijk}&=\Gamma^{[2]}_{ijk}
  -\Big(\Pi^{[1]}_{ii}(m_i^2)\frac{\partial}{\partial p_1^2}+\Pi^{[1]}_{jj}(m_j^2)\frac{\partial}{\partial p_2^2}+\Pi^{[1]}_{kk}(m_k^2)\frac{\partial}{\partial p_3^2}\Big)\Gamma^{[1]}_{ijk}\\
 &+\sum_a\Big(r_a^{(i)[1]}\Gamma^{[1]}_{ajk}+r_a^{(j)[1]}\Gamma^{[1]}_{iak}+r_a^{(k)[1]}\Gamma^{[1]}_{ija}\Big)
  -i\mu^\epsilon\sum_a\Big(r_a^{(i)[2]}\lambda_{ajk}+r_a^{(j)[2]}\lambda_{iak}+r_a^{(k)[2]}\lambda_{ija}\Big)\\
 &-i\mu^\epsilon\sum_{a,b}\Big(r_a^{(i)[1]}r_b^{(j)[1]}\lambda_{abk}+r_a^{(i)[1]}r_b^{(k)[1]}\lambda_{ajb}+r_a^{(j)[1]}r_b^{(k)[1]}\lambda_{iab}\Big)\,,
    \end{split}
\end{equation*}
where the three-point functions and their derivatives are evaluated at $p_1^2=m_i^2$, $p_2^2=m_j^2$, $p_3^2=m_k^2$. Based on the results derived in this section, we give the counterterms to two loops in the following.

\subsection{Explicit results to two loops}\label{sec:double phi3 to 2loops}

Here we collect the results for the counterterms to two loops, where $\delta_k^{[L]}$ is a homogeneous polynomial of degree $2L$ in the couplings and $\delta_{ijk}^{[L]}$ one of degree $2L+1$. Indices that appear only on the right-hand side of an equation are summed over, also when they appear more than twice, as on the masses $m_d^2$ of internal lines. Indices that appear on the left-hand side are free and are not summed. All coupling tensors below are symmetric in their indices, while the leg factor $\Omega$ introduced below is not.

For every topology, there are several contributing graphs with different mass configurations. We compute the poles of each two-loop graph on shell by splitting them into the overall divergence of the graph and the contributions of its divergent one-loop subgraphs $\gamma$. The latter are given by the pole of $\gamma$, which is local, multiplied by the one-loop graph in which $\gamma$ is contracted to a point. These one-loop graphs are evaluated on shell with the physical masses. As in \cref{sec:phi3 to 2loops}, their finite and $\mathcal{O}(\epsilon)$ parts multiply poles, but cancel in the pole masses and amplitudes.

The overall divergences are polynomial in the external momenta and masses, so we compute them with infrared rearrangement~\cite{Vladimirov:1979zm,Chetyrkin:1997fm}: we write $m_i^2=M^2+(m_i^2-M^2)$ with a common auxiliary mass $M$, expand all propagators in $(m_i^2-M^2)$, and Taylor-expand in the external momenta, keeping terms up to order $p^2$ for the self-energy and setting them to zero for the vertex correction. Each insertion of $(m_i^2-M^2)$ lowers the superficial degree of divergence by two, so at most one insertion contributes to the self-energy and none to the vertex. This leaves equal-mass vacuum integrals with squared propagators, which we reduce by integration by parts~\cite{Tkachov:1981wb,Chetyrkin:1981qh,Laporta:2000dsw} to the one-loop tadpole and the two-loop vacuum sunrise graph~\cite{Davydychev:1992mt} with unit propagator powers. All dependence on $M$ cancels, and each insertion comes with the mass $m_i^2$ of the line it sits on. Inserting the results into the pole-mass and LSZ formulas above, all non-local divergences cancel, and finiteness fixes the counterterms.

\begin{figure}[t]
    \centering
    \includegraphics[width=0.9\linewidth]{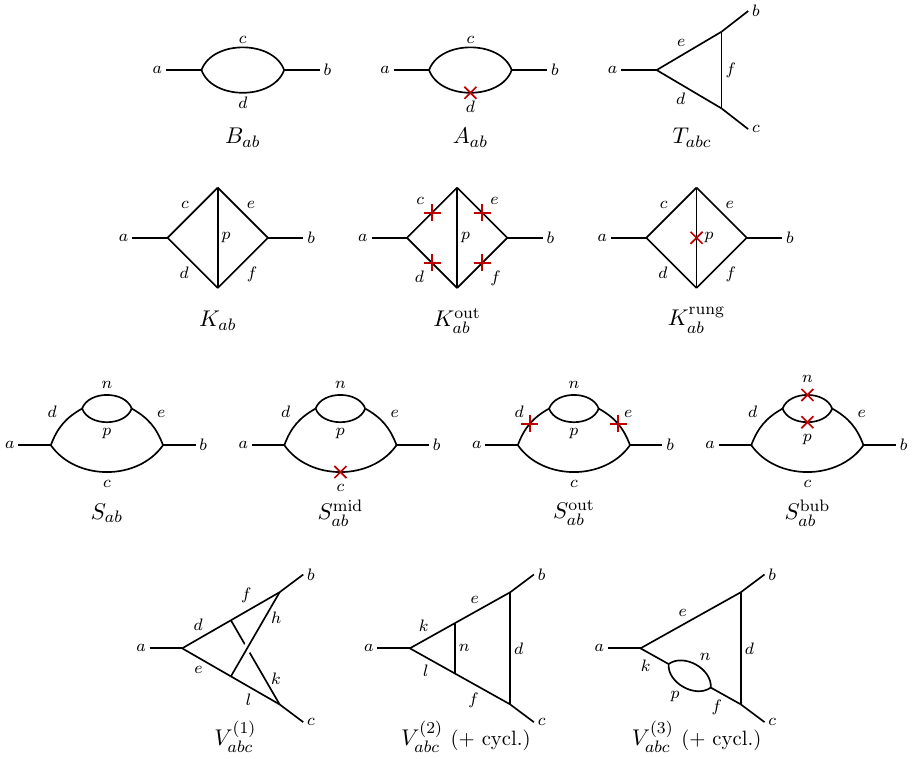}
     \captionsetup{width=\textwidth}
    \caption{Graphs underlying the coupling tensors in \cref{eq:1loop tensors,eq:2loop tensors part1,eq:2loop tensors part2,eq:2loop tensors part3}. Each vertex carries a coupling $\lambda$, each internal line a summed mass-eigenstate index, and the open lines carry the external indices. A cross on a line denotes a mass insertion on that line, and a graph with several crosses stands for the sum of the graphs with a single cross on one of the marked lines. For $V^{(2)}$ and $V^{(3)}$ the cyclic permutations of $(a,b,c)$ place the vertex correction/self-energy insertion at each vertex/propagator.}
    \label{fig:couplingtensors}
\end{figure}

Here we give the results directly without including the computation in full detail. First, it is useful to define the coupling tensors. For each of them, we add a corresponding graph for illustration in \cref{fig:couplingtensors}, where the crosses indicate the lines carrying a mass factor.
For the one-loop graphs, we introduce the tensors
\begin{equation}\label{eq:1loop tensors}
  B_{ab}=\lambda_{acd}\lambda_{bcd}\,,\qquad A_{ab}=\lambda_{acd}\lambda_{bcd}\,m_d^2\,,\qquad T_{abc}=\lambda_{ade}\lambda_{bef}\lambda_{cfd}\,.
\end{equation}
They correspond to the coupling structures of the bubble, the bubble with a mass insertion, and the triangle, i.e. the graphs in the first row in \cref{fig:couplingtensors}.
At two loops we need the tensor structures of the kite graph and the bubble with a self-energy insertion,
\begin{equation}\label{eq:2loop tensors part1}
K_{ab}=\lambda_{acd}\lambda_{bef}\lambda_{cep}\lambda_{dfp}\,,\qquad S_{ab}=\lambda_{acd}\lambda_{bce}B_{de}\,,
\end{equation}
and the same graphs with mass insertions,
\begin{equation}\label{eq:2loop tensors part2}
\hspace{-0.55cm}
    \begin{aligned}
        K^{\rm out}_{ab}&=\lambda_{acd}\lambda_{bef}\lambda_{cep}\lambda_{dfp}\,(m_c^2+m_d^2+m_e^2+m_f^2)\,,\ & K^{\rm rung}_{ab}&=\lambda_{acd}\lambda_{bef}\lambda_{cep}\lambda_{dfp}\,m_p^2\,,\\
  S^{\rm mid}_{ab}&=\lambda_{acd}\lambda_{bce}B_{de}\,m_c^2\,,\ &S^{\rm out}_{ab}&=\lambda_{acd}\lambda_{bce}\,\lambda_{dnp}\lambda_{enp}\,(m_d^2+m_e^2)\,,\\
  S^{\rm bub}_{ab}&=\lambda_{acd}\lambda_{bce}\,\lambda_{dnp}\lambda_{enp}\,(m_n^2+m_p^2)\,,        
    \end{aligned}
\end{equation}
Furthermore, we introduce tensors for the three two-loop vertex structures (non-planar, vertex insertion, self-energy insertion)
\begin{equation}\label{eq:2loop tensors part3}
  \begin{aligned} V^{(1)}_{abc}&=\lambda_{ade}\lambda_{bfh}\lambda_{ckl}\lambda_{dfk}\lambda_{ehl}\,,\qquad
  V^{(2)}_{abc} = \lambda_{akl}\lambda_{bde}\lambda_{cdf}\lambda_{ekn}\lambda_{fln} + \text{cycl.}\,, \\
V^{(3)}_{abc} &= \lambda_{aek}\lambda_{bde}\lambda_{cdf}B_{fk} + \text{cycl.}\,,
  \end{aligned}  
\end{equation}
where ``cycl.'' adds the two cyclic permutations of $(a,b,c)$, i.e. the vertex correction/self-energy is placed at each of the three vertices/propagators.

All these tensors are fully symmetric in their external indices. To give the results in a compact form, we define the combinations
\small
\begin{equation*}
    \begin{aligned}
          X&=\frac{1}{(4\pi)^6}\left(\Big(\frac1{24\eps^2}-\frac1{36\eps}\Big)K+\Big(-\frac1{144\eps^2}+\frac{11}{864\eps}\Big)S\right),\nonumber\\
  Y&=\frac{1}{(4\pi)^6}\left(\Big(\frac1{16\eps^2}-\frac1{32\eps}\Big)K^{\rm out}-\frac1{8\eps}K^{\rm rung}
     +\Big(-\frac1{48\eps^2}+\frac7{288\eps}\Big)\big(S^{\rm mid}+S^{\rm out}\big)\right.\\
     &\left. +\Big(\frac{1}{16\eps^2}-\frac1{32\eps}\Big)S^{\rm bub}\right),\nonumber\\
  U&=\frac{1}{(4\pi)^6}\left(-\frac1{8\eps}V^{(1)}+\Big(\frac1{8\eps^2}-\frac1{16\eps}\Big)V^{(2)}+\Big(-\frac1{48\eps^2}+\frac7{288\eps}\Big)V^{(3)}\right).
    \end{aligned}
\end{equation*}\normalsize
Here $X$, $Y$ and $U$ are defined such that $-(X_{ab}p^2-Y_{ab})$ and $i\mu^\epsilon U_{abc}$ are the overall divergences  of the self-energy and vertex correction at two loops after subtracting the contributions of their one-loop subgraphs.

Furthermore, we define two short-hand notations for sums of contractions of a three-tensor with a two-tensor. Intuitively, they correspond to dressing one or two legs attached to a vertex. More specifically, for a matrix $A$ and a symmetric three-tensor $t$, let
\begin{equation*}
  \begin{aligned}
      \langle A,t\rangle_{abc}&=A_{ia}t_{ibc}+A_{ib}t_{aic}+A_{ic}t_{abi}\qquad &&(A\text{ on each leg}),\nonumber\\
  \langle\!\langle A,t\rangle\!\rangle_{abc}&=A_{ia}A_{jb}t_{ijc}+A_{ia}A_{jc}t_{ibj}+A_{ib}A_{jc}t_{aij}\qquad &&(A\text{ on each pair of legs}).
  \end{aligned}  
\end{equation*}
With these definitions, we may now give the results for the counterterms in a compact form. At one loop, we find
\begin{equation}\label{eq:ct2l part1}
    \begin{aligned}
        \delta^{[1]}_k &= -\frac{A_{kk}}{2(4\pi)^3\epsilon} - 2\,\Omega^{[1]}_{kk}m_k^2 ,\qquad&
\delta^{[1]}_{ijk} &= -\frac{T_{ijk}}{2(4\pi)^3\epsilon} - \langle\Omega^{[1]},\lambda\rangle_{ijk},\\
\Omega^{[1]}_{kk} &= -\frac{B_{kk}}{24(4\pi)^3\epsilon},\qquad&
\Omega^{[1]}_{kl} &= -\frac{1}{2(4\pi)^3\epsilon}\,\frac{A_{kl}-m_l^2B_{kl}/6}{m_k^2-m_l^2}\quad(k\neq l).
    \end{aligned}
\end{equation}
Here $\Omega^{[1]}$ is the one-loop part of the leg factor
$\Omega = 1+\Omega^{[1]}+\Omega^{[2]}+\cdots$, a matrix that generalizes $Z_\mathrm{MS}^{1/2}$ of \cref{sec:comp MS scheme}. Its diagonal is the divergent residue and its off-diagonal part the divergent mixing on the leg. Correspondingly, $-\langle\Omega^{[1]},\lambda\rangle$ is the analogue of $-\tfrac32\lambda\,\delta^{[1]}_\mathrm{MS}$ in \cref{eq:comparison CT}, an insertion of $-\Omega^{[1]}$ on every leg of the vertex.

At two loops,
\begin{equation}\label{eq:ct2l part2}
  \begin{split}
\delta^{[2]}_k &= Y_{kk} - m_k^2X_{kk} - 2\,\Omega^{[1]}_{kk}\delta^{[1]}_k
  + \sum_{l\neq k}(m_k^2-m_l^2)\bigl(\Omega^{[1]}_{lk}\bigr)^2\, ,\\
\delta^{[2]}_{ijk} &= \Bigl[\,U + \frac{\langle\Omega^{[1]},T\rangle}{2(4\pi)^3\epsilon}
  + \langle\Omega^{[1]}\Omega^{[1]}-\Omega^{[2]},\lambda\rangle
+\langle\!\langle\Omega^{[1]},\lambda\rangle\!\rangle\Bigr]_{ijk}\,,
  \end{split}
\end{equation}
with the two-loop part of the leg factor,
\begin{equation*}
    \begin{split}
        \Omega^{[2]}_{kk} &= \tfrac12\bigl(X_{kk} - \Omega^{[1]}_{ik}\Omega^{[1]}_{ik}\bigr)\,,\\
\Omega^{[2]}_{kl} &= \frac{Y_{kl} - m_l^2X_{kl} - \Omega^{[1]}_{ik}\Omega^{[1]}_{il}(m_i^2-m_l^2)
  - \Omega^{[1]}_{lk}\delta^{[1]}_l - \Omega^{[1]}_{kl}\delta^{[1]}_k}{m_k^2-m_l^2}\quad(k\neq l)\,,
    \end{split}
\end{equation*}
and $(\Omega^{[1]}\Omega^{[1]})_{ab}=\Omega^{[1]}_{ai}\Omega^{[1]}_{ib}$ denotes standard matrix multiplication.

From these counterterms, we obtain the one-loop RGEs
\begin{equation}\label{eq: RGE double phi3}
    \beta_{ijk}=-\epsilon\lambda_{ijk}+\frac{1}{(4\pi)^3}\left(\langle\omega,\lambda\rangle_{ijk}-T_{ijk}\right),\qquad \mu\frac{dm_k^2}{d\mu}=\frac{1}{(4\pi)^3}\left(\frac{B_{kk}}{6}m_k^2-A_{kk}\right),
\end{equation}
where $\omega_{kk}=B_{kk}/12$ and $\omega_{kl}=(A_{kl}-m_l^2B_{kl}/6)/(m_k^2-m_l^2)$ for $k\neq l$. Here $\omega/(4\pi)^3=\Omega^{-1}\mu d\Omega/d\mu$ is the one-loop anomalous dimension of the leg factor, so that $\beta$ has the standard form of a vertex contribution plus an anomalous dimension on each leg. The symmetric part of $\omega$, that is $B/12$, is the usual field anomalous dimension, while its antisymmetric part contains the denominators $m_k^2-m_l^2$, as found at one loop in~\cite{Bijnens:2018rqw}. In mass-independent schemes, this antisymmetric part is a matter of convention~\cite{Herren:2021yur}, whereas here it is fixed by keeping the fields in their mass basis. We also checked that dropping the antisymmetric part would lead to the standard one-loop $\beta$-function of multi-field $\phi^3$ theory~\cite{Gracey:2015fia}.

Let us also generalize the consistency conditions from \cref{sec:RGE and pole consistency} to this theory. To do so, we write
\begin{equation*}
\delta_{ijk}=\sum_{l=1}^\infty\frac{\mathscr{A}_{ijk,l}}{\epsilon^l}\,,\qquad\delta_{k}=\sum_{l=1}^\infty\frac{\mathscr{B}_{k,l}}{\epsilon^l}\,.
\end{equation*}
Requiring the bare parameters to be $\mu$-independent gives
\begin{equation*}
    \begin{aligned}
    \widehat{\beta}_{ijk}&=\left(\lambda_{abc}\frac{\partial}{\partial\lambda_{abc}}-1\right)\mathscr{A}_{ijk,1}\,,\qquad\quad\left(\lambda_{abc}\frac{\partial}{\partial\lambda_{abc}}-1\right)\mathscr{A}_{ijk,l+1}&=&\mathscr{D}\mathscr{A}_{ijk,l}\,,\\
        \mu\frac{d m_k^2}{d\mu}&=\lambda_{abc}\frac{\partial}{\partial\lambda_{abc}}\mathscr{B}_{k,1}\,,\qquad\qquad\qquad\qquad\qquad \lambda_{abc}\frac{\partial}{\partial\lambda_{abc}}\mathscr{B}_{k,l+1}&=&\mathscr{D}\mathscr{B}_{k,l},\ \mathrm{for}\ l\ge 1\,,
    \end{aligned}
\end{equation*}
with
\begin{equation*}
\mathscr{D}=\widehat\beta_{abc}\,\frac{\partial}{\partial\lambda_{abc}}
+\sum_n \mu \frac{d m_n^2}{d \mu}\, \frac{\partial}{\partial m_n^2}\,,
\end{equation*}
where we see an explicit mass dependence. With these equations, one can check that \eqref{eq:ct2l part2} is consistent.

These results are the direct matrix generalization of \cref{eq:CT relations,eq:comparison CT}. The local poles left after subtracting subdivergences take the role of the MS counterterms, and $\Omega$ that of $Z_\mathrm{MS}^{1/2}$. Each leg of the lower-order mass and coupling terms is dressed with $\Omega^{-1} = 1-\Omega^{[1]}+(\Omega^{[1]}\Omega^{[1]}-\Omega^{[2]})+\dots$, in the same pattern as in \cref{eq:comparison CT}, so each term has a direct single-field counterpart. The genuinely new ingredients are the off-diagonal entries of $\Omega$, which describe the divergent mixing on the legs, and the last term in the two-loop mass counterterm, which arises because the leg mixing connects fields of different masses. Only these contain the
denominators $m_k^2-m_l^2$, as one can also see from the fact that the denominators are absent for couplings that do not mix the fields, $\lambda_{112}=\lambda_{122}=0$. 
The single-field limit, where these contributions vanish, can be obtained by replacing $\Omega^{[1]}\to\tfrac12\delta^{[1]}_\mathrm{MS}$ and $\Omega^{[2]}\to\tfrac12\delta^{[2]}_\mathrm{MS}-\tfrac18\bigl(\delta^{[1]}_\mathrm{MS}\bigr)^2$ (since $\Omega$ becomes $Z_\mathrm{MS}^{1/2}$), and we recover the counterterms of standard $\phi^3$ theory,
\begin{equation*}
  \delta_{m^2}=-\frac{5}{12\eps}\frac{m^2\lambda^2}{(4\pi)^3}+\Big(\frac{35}{144\eps^2}-\frac{97}{432\eps}\Big)\frac{m^2\lambda^4}{(4\pi)^6},\quad
  \delta_\lambda=-\frac3{8\eps}\frac{\lambda^3}{(4\pi)^3}+\Big(\frac{27}{128\eps^2}-\frac{125}{576\eps}\Big)\frac{\lambda^5}{(4\pi)^6}.
\end{equation*}

The mass-dependent denominators in the mixed theory also affect the RG evolution. Since the coupling counterterms depend on the mass ratio $m_1^2/m_2^2$, already starting at one loop through the off-diagonal entries of $\Omega^{[1]}$, so do the $\beta$-functions. Hence, the running of the couplings is coupled to that of the masses. As the counterterms remain pure poles, the masses enter only through this ratio. 

After deriving the explicit counterterms to two loops, we will now also generalize the all-order formalization of the minimal renormalization from \cref{sec:formalization phi3} to the mixed scalar theory.

\subsection{Formalization}\label{sec:double phi3 formalization}

In this subsection, we consider the Lagrangian of \cref{eq: Lagrangian double phi3},
\begin{equation*}
        \mathcal{L} = \frac{1}{2}\partial_\mu \phi_{i,0} \partial^\mu \phi_{i,0} - \frac{1}{2} m_{i,0}^2 \phi_{i,0}^2 - \frac{\lambda_{ijk,0}}{3!} \phi_{i,0}\phi_{j,0}\phi_{k,0} - h_{i,0} \phi_{i,0}\,,
\end{equation*}
where $i,j,k$ are each summed over the values $1,2$, and $\lambda_{ijk}$ is fully symmetric.
In this theory, there are off-diagonal divergent two-point graphs which cannot be rendered finite by a diagonal field renormalization. There is thus no mass-independent analogue of the MS scheme: making all amputated Green's functions finite requires either off-diagonal mass counterterms together with a symmetric field renormalization~\cite{Bijnens:2018rqw}, or a non-symmetric field renormalization, see Remark~\ref{remark: non-symmetric field renormalization}. However, the minimal scheme generalizes very naturally and does not require adding extra counterterms. It is defined by the following:

\begin{itemize}
    \item[(M1)] The bare physical parameters are expressed as \begin{equation*}
        m_{i,0}^2=m_i^2+\delta_i\,,\qquad \lambda_{ijk,0}=\mu^{\epsilon}(\lambda_{ijk}+\delta_{ijk})\,,\qquad i,j,k=1,2\,.
    \end{equation*}
    \item[(M2)] The counterterms $\delta_1$, $\delta_2$ and $\delta_{ijk}$ are formal power series in $\lambda_{ijk}$ with all coefficients being pure poles in $\epsilon$.
    \item[(M3)] For convenience, we fix $h_{i,0}$ order by order by demanding $\bra{\Omega}\phi_{i,0}\ket{\Omega}=0$.
    \item[(M4)] Only physical observables, the pole masses $m_{i P}^2$ and the $S$-matrix elements $i\mathcal{M}_{i_1\dots i_n}$, are required to be finite.
\end{itemize}
\begin{remark}
    Note that Remarks \ref{rem:1} and \ref{rem:2} from the single-field case carry over to this theory straightforwardly. As mentioned there, we include (M3) only for convenience and to generalize this scheme to any theory, (M4) is the guiding principle. 
\end{remark}

In the following, we prove renormalizability of the mixed theory in the minimal scheme, following the same logic as in the proof for standard $\phi^3$ theory. It can be understood as a generalization of \cref{sec:formalization phi3} from scalar to matrix-valued propagators.

We start by defining
\begin{equation}\label{eq:abc ct}
    i(a_{ij} p^2-b_{ij}),\qquad -i\mu^{\epsilon} c_{ijk}
\end{equation}
as the negative of the local divergences of the two- and three-point functions, respectively, that are left after subtracting all (non-local) divergences that arise from divergent subgraphs. Here, the matrices $a,b$ are symmetric and $c$ is a three-tensor. 
The quantities $a, b, c$ are the generalisation of $\delta_{MS}, \delta_{m^2,MS}, \delta_{\lambda,MS}$ of \cref{sec:formalization phi3}, in the sense that they are the local divergences of the two- and three-point functions after removing subdivergences, up to a minus sign. The crucial difference is that $b$ is not diagonal. A symmetric field-renormalization matrix generates off-diagonal kinetic and mass counterterms with the relation $b_{12}=a_{12}(m_1^2+m_2^2)/2$, so together with diagonal mass counterterms it cannot absorb both $a_{12}$ and $b_{12}$, unlike the MS counterterms in Section~\ref{sec:formalization phi3} (see also Remark~\ref{remark: non-symmetric field renormalization}). This requires either an additional off-diagonal mass counterterm~\cite{Bijnens:2018rqw} or a non-symmetric field renormalization with coefficients depending on $m_1^2-m_2^2$, such as $\Omega$ in Eq.~\eqref{eq:relation pif and pi}.

Nonetheless, in the same way as for standard $\phi^3$ theory in \cref{sec:formalization phi3}, it follows by induction that if we add the Feynman rules in \cref{eq:abc ct} to the standard ones, the computed Green's functions are finite.
Insertions of these extra Feynman rules can then be resummed to give the effective Feynman rules
\begin{equation*}
   -i \mu^\epsilon g_{F\,ijk}= -i\mu^\epsilon(\lambda_{ijk}+c_{ijk})\,, \qquad \pi_{F}(q^2)=i [(1+a)q^2-(m^2+b)]^{-1}\,,
\end{equation*}
where $m^2=\text{diag}(m_1^2,m_2^2)$. Using these two Feynman rules yields fully finite Green's functions directly.

We can repeat the same exercise in the minimal scheme and resum counterterm insertions, which leads to the Feynman rules
\begin{align*}
    -i\mu^\epsilon g_{ijk}= -i\mu^\epsilon(\lambda_{ijk}+\delta_{ijk})\,, \qquad \pi(q^2)=\frac{i}{q^2-(m^2+\delta m^2)}\,,
\end{align*}
with $\delta m^2=\text{diag}(\delta_1, \delta_2)$.
To define the counterterms of the minimal scheme, $\delta_1$, $\delta_2$ and $\delta_{ijk}$, we impose
\begin{align}\label{eq:relation pif and pi}
    \pi_{F}(q^2) =\left(\Omega^{-1}\right) \pi(q^2) \left(\Omega^{-1}\right)^T\,, \qquad g_{F\,ijk} =\Omega_{ai} \Omega_{bj} \Omega_{ck} g_{abc}\,,
\end{align}
with $\Omega= O^T (1+a)^{1/2}$ and $O$ orthogonal. Then, following from \cref{eq:relation pif and pi}, $O$ and $\delta_k$ are defined implicitly through 
\begin{equation}\label{eq: counterterm relation new2}
\begin{split}
    O (m^2+\text{diag}(\delta_1, \delta_2))O^T &= (1+a)^{-1/2} (m^2+b)(1+a)^{-1/2}\,,\\
\lambda_{ijk}+c_{ijk} &=\Omega_{ai} \Omega_{bj} \Omega_{ck} (\lambda_{abc}+\delta_{abc})\,,
\end{split}
\end{equation}
i.e., $O$ diagonalizes $(1+a)^{-1/2} (m^2+b)(1+a)^{-1/2}$ and the resulting diagonal matrix is $(m^2+\delta m^2)$. This is a direct generalization of \cref{eq: counterterm relation new} and taking the single-field limit simply amounts to setting $O \to1$ and $a\to\delta_\mathrm{MS}$, so that $\Omega\to Z_\mathrm{MS}^{1/2}$.

We now denote by $\cI_{G,i_1,\dots,i_E}(\pi_X,g_X)$ a Feynman integral for a connected 1PI graph $G=(I,V)$ with external legs $E$ and internal edges $I$, where the internal edges have propagators $\pi_X$ and vertices $V$ have couplings $-i\mu^\epsilon g_X$. 

Then, one finds that $\Omega$ cancels every time an internal propagator meets a vertex, such that in total, only one factor of $\Omega$ per external leg remains. Thus, it follows for every connected 1PI graph $G$ with $|E|\ge 2$ external legs that
\begin{equation*}
    \cI_{G,i_1,\dots,i_{|E|}}(\pi,g)=\Omega^{-1}_{j_1 i_1} \cdots \Omega^{-1}_{j_{|E|} i_{|E|}}\cI_{G,j_1,\dots,j_{|E|}}(\pi_{F},g_{F})\,.
\end{equation*}
Since this identity is true on the level of graphs we get directly for the amputated Green's functions
\begin{equation}\label{eq:Gamma relation min and MS2}
    \Gamma_{i_1,\dots,i_n}=\Omega^{-1}_{j_1 i_1} \cdots \Omega^{-1}_{j_n i_n}\Gamma_{F,j_1,\dots,j_n}\,.
\end{equation}
\begin{remark}\label{remark: non-symmetric field renormalization}
This equation shows that all Green's functions could be rendered finite without explicit off-diagonal counterterms, but by introducing the non-symmetric field renormalization $\phi_{0,i}=\Omega_{ij}\phi_{F,j}$. The off-diagonal entries of $\Omega$ contain the denominator $m_i^2-m_j^2$ and are therefore obviously mass dependent, and the anomalous dimension of $\Omega$ rotates the fields under RG evolution. The renormalized masses and couplings coincide with those of the minimal scheme and this field renormalization simply renders unobservable Green's functions finite. The minimal scheme cleanly and naturally omits this step.
\end{remark}

From the relation of the counterterms in the two schemes in \eqref{eq: counterterm relation new2}, it is clear that the minimal scheme counterterms $\delta_i/m_i^2$ and $\delta_{ijk}$ are unique
pure poles in $\epsilon$, independent of external momenta and $\mu$, but depending on the masses only through the ratio $m_1^2/m_2^2$.

We stress here that according to \cref{eq:Gamma relation min and MS2}, all amputated Green's functions remain divergent in this scheme, with the crucial property that their divergences factorize into one factor $\Omega^{-1}$ per external leg. This is an identity between formal power series in the couplings and thus holds order by order. As we will show now, this implies that the physical observables are finite in the minimal scheme, even though computed from divergent Green's functions. 

The pole masses $m_{i P}^2$ are the solutions of
\begin{equation*}
    \left.\det((G(p^2))^{-1})\right|_{p^2=m_{iP}^2}= \det((\Omega)^{-1})^2 \left.\det((G_{F}(p^2))^{-1})\right|_{p^2=m_{i P}^2}=0\,.
\end{equation*}
Since the divergence factorizes completely (and is non-vanishing), the pole mass is finite.

Let $R^{(e)}$ be the matrix-valued residue of the two-point function in the minimal scheme on the pole mass $m_{e P}^2$ of particle $e$, where $e=1,2$. We denote by $R^{(e)}_{F}$ the same quantity computed with the resummed Feynman rules that remove all divergences. It follows that
\begin{equation*}
    \begin{split}
        R^{(e)}_{ij} &= \lim_{p^2\to m_{e P}^2}-i(p^2-m_{e P}^2)G_{ij}(p^2,m^2) = \lim_{p^2\to m_{e P}^2}-i(p^2-m_{e P}^2)G_{F,ab}(p^2,m^2) \Omega_{ia} \Omega_{jb} \\
    &=(R_{F}^{(e)})_{ab}\Omega_{ia} \Omega_{jb}\,.
    \end{split}
\end{equation*}
Using the relation in \cref{eq:rank1 rel R} which originates from the fact that $R^{(e)}$, $e=1,2$, are rank-one matrices, it is easy to show that
\begin{align}\label{eq:R rank 1 property}
    \frac{R_{ea}^{(e)}}{(R_{ee}^{(e)})^{1/2}} = \frac{(R_{F})_{ej}^{(e)}}{((R_{F})_{ee}^{(e)})^{1/2}} \Omega_{aj} \,,
\end{align}
which is the combination entering \cref{eq:M with mixing}.
After establishing this relation, we can finally turn to $n$-point matrix elements. According to the modified LSZ theorem for mixing on the legs \cite{Amoros:2001cp}, they are given by
\begin{align*}
i\cM_{e_1\dots e_n} = \frac{R_{e_1 i_1}^{(e_1)}\dots R_{e_n i_n}^{(e_n)}}{\sqrt{R_{e_1 e_1}^{(e_1)}\dots R_{e_n e_n}^{(e_n)}}} \Gamma_{i_1\dots i_n} \,.
\end{align*}
Expressing the right hand side in terms of the quantities computed from the finite Feynman rules and using \cref{eq:R rank 1 property}, we find
\begin{align*}
i\cM_{e_1\dots e_n} &= \frac{(R_{F})_{e_1 j_1}^{(e_1)}\dots (R_{F})_{e_n j_n}^{(e_n)}}{\sqrt{(R_{F})_{e_1 e_1}^{(e_1)}\dots (R_{F})_{e_n e_n}^{(e_n)}}}  \Omega_{i_1 j_1} \dots \Omega_{i_n j_n} (\Omega^{-1})_{k_1 i_1} \dots (\Omega^{-1})_{k_n i_n}(\Gamma_{F})_{k_1\dots k_n}\\
&= \frac{(R_{F})_{e_1 j_1}^{(e_1)}\dots (R_{F})_{e_n j_n}^{(e_n)}}{\sqrt{(R_{F})_{e_1 e_1}^{(e_1)}\dots (R_{F})_{e_n e_n}^{(e_n)}}}(\Gamma_{F})_{j_1\dots j_n}= i(\cM_F)_{e_1\dots e_n}\,.
\end{align*}
This proves that all matrix elements are finite in the minimal scheme.

Comparing with the explicit results for the counterterms in \cref{sec:double phi3 to 2loops}, the one-loop values are
\begin{equation*}
    a^{[1]}=-\frac{B}{12(4\pi)^3\epsilon}\,,\qquad b^{[1]}=-\frac{A}{2(4\pi)^3\epsilon}\,,\qquad c^{[1]}=-\frac{T}{2(4\pi)^3\epsilon}\,,
\end{equation*}
while at two loops
\begin{equation*}
    a^{[2]}=X\,,\qquad b^{[2]}=Y\,, \qquad c^{[2]}=U\,.
\end{equation*}
Expanding \cref{eq: counterterm relation new2} with these values reproduces the counterterms in \cref{eq:ct2l part1,eq:ct2l part2}.

\section{Conclusions}
We have shown in scalar field theories with and without mixing that requiring only physical observables to be finite leads to a consistent renormalization scheme to all loop orders. In this minimal renormalization scheme, only the physical parameters (i.e. masses and essential couplings) are renormalized. This, in particular, leaves the fields unrenormalized and every Green's function remains divergent and contains non-local divergences, even after renormalization. Nevertheless, on the level of observables (pole masses and $S$-matrix elements) the non-local divergences still cancel and the observables can be consistently renormalized by local counterterms. 

The power of the minimal renormalization scheme becomes particularly apparent for theories with loop-induced mixing. In the two-scalar model, making all Green's functions finite would require either counterterms for kinetic and mass mixing, not corresponding to any parameter in the Lagrangian in a diagonal basis, or a mass-dependent non-symmetric field renormalization under which the field basis rotates under RG evolution. In the minimal scheme, all divergences are absorbed on the level of pole masses and $S$-matrix elements by parameters already present in the Lagrangian. The price to pay for this is that the counterterms, although still pure poles in $\epsilon$, depend on denominators of the form $m_i^2-m_j^2$. These denominators are induced by the LSZ formula with mixing on the external legs and they make the RGEs depend on the mass ratio. However, with these counterterms the RG running does not induce mixing between the fields, and they remain in their mass basis throughout, in agreement with the one-loop results of~\cite{Bijnens:2018rqw,Forner:2025zbz}.

\section*{Acknowledgments}
F.F. is supported by the research unit FOR 5582 “Modern Foundations of Scattering Amplitudes” funded by the Deutsche Forschungsgemeinschaft
(DFG, German Research Foundation) — Projektnummer 508889767.

F.T. is funded by the European Union ERC Synergy Grant MaScAmp 101167287. Views and opinions expressed are however those of the author(s) only and do not necessarily reflect those of the European Union or the European Research Council. Neither
the European Union nor the granting authority can be held responsible for them. 
\appendix
\crefalias{section}{appendix}
\section{Evaluation of integrals} \label{sec:appendix}
\tikzset{
  graph/.style={x=0.75cm, y=0.75cm, line width=0.6pt, line cap=round,
                line join=round,
                baseline={([yshift=-\the\fontdimen22\textfont2]0,0)}},
  gdot/.style={fill, circle, inner sep=0pt, minimum size=4.5pt},
}
\newcommand{\gleg}{0.5}   
\newcommand{\gh}{0.6}     

\newcommand{\GTadpole}{\begin{tikzpicture}[graph]
  \draw (-\gleg,0) -- (0,0);
  \draw (0.4,0) circle (0.4);
\end{tikzpicture}}

\newcommand{\GBubble}{\begin{tikzpicture}[graph]
  \draw (-\gleg,0) -- (0,0) (1.2,0) -- (1.2+\gleg,0);
  \draw (0.6,0) circle (0.6);
\end{tikzpicture}}
\newcommand{\GBubbleDot}{\begin{tikzpicture}[graph]
  \draw (-\gleg,0) -- (0,0) (1.2,0) -- (1.2+\gleg,0);
  \draw (0.6,0) circle (0.6);
  \node[gdot] at (0.6,0.6) {};
\end{tikzpicture}}

\newcommand{\GKite}{\begin{tikzpicture}[graph]
  \draw (-\gleg,0) -- (0,0) (1.2,0) -- (1.2+\gleg,0);
  \draw (0,0) -- (0.6,\gh) -- (1.2,0) -- (0.6,-\gh) -- cycle;
  \draw (0.6,\gh) -- (0.6,-\gh);
\end{tikzpicture}}
\newcommand{\GBubbleSE}{\begin{tikzpicture}[graph]
  \draw (-\gleg,0) -- (0,0) (1.2,0) -- (1.2+\gleg,0);
  \draw (1.2,0) arc (0:-180:0.6);
  \draw (0,0) arc (180:112:0.6);
  \draw (1.2,0) arc (0:68:0.6);
  \draw (0.6,0.6) circle (0.21);
\end{tikzpicture}}

\newcommand{\GTriangle}{\begin{tikzpicture}[graph]
  \draw (-\gleg,0) -- (0,0);
  \draw (1,\gh) -- (1+\gleg,\gh) (1,-\gh) -- (1+\gleg,-\gh);
  \draw (0,0) -- (1,\gh) -- (1,-\gh) -- cycle;
\end{tikzpicture}}
\newcommand{\GTriangleDot}{\begin{tikzpicture}[graph]
  \draw (-\gleg,0) -- (0,0);
  \draw (1,\gh) -- (1+\gleg,\gh) (1,-\gh) -- (1+\gleg,-\gh);
  \draw (0,0) -- (1,\gh) -- (1,-\gh) -- cycle;
  \node[gdot] at (0.5,0.5*\gh) {};
\end{tikzpicture}}

\newcommand{\GLadder}{\begin{tikzpicture}[graph]
  \draw (-\gleg,0) -- (0,0);
  \draw (1.6,\gh) -- (1.6+\gleg,\gh) (1.6,-\gh) -- (1.6+\gleg,-\gh);
  \draw (0,0) -- (0.8,\gh) -- (1.6,\gh) -- (1.6,-\gh) -- (0.8,-\gh) -- cycle;
  \draw (0.8,\gh) -- (0.8,-\gh);
\end{tikzpicture}}
\newcommand{\GNonplanar}{\begin{tikzpicture}[graph]
  \draw (-\gleg,0) -- (0,0);
  \draw (1.6,\gh) -- (1.6+\gleg,\gh) (1.6,-\gh) -- (1.6+\gleg,-\gh);
  \draw (0.8,-\gh) -- (0,0) -- (0.8,\gh) -- (1.6,\gh);
  \draw (0.8,-\gh) -- (1.6,-\gh);
  \draw (0.8,\gh) -- (1.6,-\gh);
  \draw[white, line width=3pt] ($(0.8,-\gh)!0.3!(1.6,\gh)$) -- ($(0.8,-\gh)!0.7!(1.6,\gh)$);
  \draw (0.8,-\gh) -- (1.6,\gh);
\end{tikzpicture}}
\newcommand{\GTriangleSE}{\begin{tikzpicture}[graph]
  \draw (-\gleg,0) -- (0,0);
  \draw (1,\gh) -- (1+\gleg,\gh) (1,-\gh) -- (1+\gleg,-\gh);
  \draw (1,-\gh) -- (0,0) -- (1,\gh) -- (1,0.3) (1,-0.3) -- (1,-\gh);
  \draw (1,0) circle (0.3);
\end{tikzpicture}}
For a Feynman integral associated with a graph $G=(I,V)$ with $L$ loops and symmetry factor $S(G)$ we use the physical normalization convention
\begin{equation}
    \frac{(-i\mu^\epsilon\lambda)^{|V|}}{S(G)}\int \prod_{l=1}^L\frac{d^Dk_l}{(2\pi)^D}\prod_{j\in I}\frac{i}{q_j^2-m^2}\,.
\end{equation}
A dot on a line of a graph denotes the squared propagator $i/(q^2-m^2)^2=\partial_{m^2}\, i/(q^2-m^2)$,
with all other factors as above. Furthermore, we use the one-point graph
\begin{equation}
  \GTadpole = \frac{-i\mu^\epsilon\lambda}{2}\int\!\frac{d^Dk}{(2\pi)^D}\,\frac{i}{k^2-m^2}
  = \frac{-i\lambda\, m^4\mu^{-\epsilon}}{4(4\pi)^3}\Big(\frac1\epsilon+\frac32+L\Big)+\mathcal{O}(\epsilon)\,.
\end{equation}

For our purpose, we need the one-loop integrals to finite order in the dimensional regulator, and only the divergent parts of the two-loop integrals. Furthermore, we give the three-point graphs directly evaluated at $p^2=m^2$ while we give the two-point graphs as a function of $p^2$ since also their derivatives enter our computation. In the following we write $L= \log(4\pi)-\gamma_E+\log\frac{\mu^2}{m^2}$, $\beta=\sqrt{1-4m^2/p^2}$ and $y=(\beta-1)/(\beta+1)$.

For the two-point graphs we find at one loop
\begin{align*}
\GBubble =&\ \frac{i \lambda^2}{2(4\pi)^3}\left(\frac{1}{\epsilon}\frac{p^2-6m^2}{6}+\frac{p^2-6m^2}{6}L\right.\\
& \left.+\frac{4p^2}{9}-\frac{7m^2}{3}+\frac{p^2-4m^2}{6}\beta\log(y)+\mathcal{O}(\epsilon)\right)\,,\\[1.5ex]
\GBubbleDot =&\ \frac{1}{4m^2-p^2}\Big[(D-3)\,\GBubble
    - \frac{(D-2)\lambda\mu^\epsilon}{2m^2}\,\GTadpole\Big]\,,
\end{align*}
and at two loops
\begin{align*}
\GKite =&\ \frac{i\,\lambda^4}{(4\pi)^6}\left(\frac{p^2-6m^2}{24\epsilon^2}\right.\\
&\left.+\frac{3p^2-17m^2+(p^2-6m^2)L+(p^2-4m^2)\,\beta\log(y)}{12\epsilon} +\mathcal{O}(\epsilon^0)\right)\,,\\[1.5ex]
\GBubbleSE =&\ \frac{i\,\lambda^4}{(4\pi)^6}\left(-\frac{p^2+9m^2}{144\epsilon^2}
\right.\\
&\left.-\frac{1}{\epsilon}\left[\frac{p^2+9m^2}{72}L
+\frac{43p^2}{864}+\frac{61m^2}{288}+\frac{p^2+11m^2}{72}\,\beta\log(y)\right] +\mathcal{O}(\epsilon^0)\right)\,.
\end{align*}

For the three-point graphs at one loop, which we only need evaluated on-shell, we simply define $T$ as a numerical constant such that the triangle with all legs on-shell equals
\begin{equation*}
\GTriangle =\frac{-i\mu^\epsilon \lambda^3}{2(4\pi)^3}\left(\frac{1}{\epsilon}+L+T + \mathcal{O}(\epsilon)\right)\,.
\end{equation*}
For our purposes, the precise form of $T$ is irrelevant.
The triangle with a squared propagator can be reduced as
\begin{equation*}
\GTriangleDot = \frac{D-4}{4m^2}\,\GTriangle
   - \frac{D-3}{3m^4}\,\lambda\mu^\epsilon\,\GBubble
   +\frac{(D-2)\lambda^2\mu^{2\epsilon}}{6m^6}\,\GTadpole\,.
\end{equation*}
Finally, the two-loop three-point graphs give
\begin{align*}
\GLadder =&\ -\frac{i\,\mu^\epsilon\lambda^5}{(4\pi)^6}\left(\frac{1}{8\epsilon^2}
 +\frac{1}{\epsilon}\left[\frac{1}{16}+\frac{L+T}{4}\right]\right)\,,\\[1.5ex]
\GNonplanar =&\ -\frac{i\,\mu^\epsilon\lambda^5}{(4\pi)^6}\,\frac{1}{8\epsilon}\,,\\[1.5ex]
\GTriangleSE =&\ -\frac{i\,\mu^\epsilon\lambda^5}{(4\pi)^6}\left(-\frac{1}{48\epsilon^2}
 +\frac{1}{\epsilon}\left[-\frac{7}{288}-\frac{L+T}{24}-\frac{5}{48}\Big(3 - T - \frac{\pi}{\sqrt3}\Big)\right]\right)\,.
\end{align*}

\bibliographystyle{JHEP}
\bibliography{library}
\end{document}